\pdfoutput=1
\documentclass[11pt,a4paper]{amsart}

\usepackage[T1]{fontenc}
\usepackage[utf8]{inputenc}
\usepackage{lmodern}
\usepackage[english]{babel}
\usepackage[a4paper,margin=2.6cm]{geometry}
\usepackage{amsmath,amssymb,amsthm,mathtools}
\usepackage{mathdots}
\usepackage{enumitem}
\usepackage{booktabs}
\usepackage{xcolor}
\usepackage{placeins}
\usepackage[colorlinks=true,citecolor=blue,linkcolor=blue,urlcolor=blue]{hyperref}

\newtheorem{teo}{Theorem}[section]
\newtheorem{pro}[teo]{Proposition}
\newtheorem{cor}[teo]{Corollary}
\newtheorem{lem}[teo]{Lemma}
\theoremstyle{definition}
\newtheorem{de}[teo]{Definition}
\newtheorem{rem}[teo]{Remark}

\newtheorem{prob}[teo]{Problem}

\numberwithin{equation}{section}
\newcommand{\fq}{\mathbb{F}_q}
\newcommand{\M}{\mathcal{M}}
\newcommand{\I}{\mathfrak{I}}
\newcommand{\Es}[1]{E_{#1}}
\newcommand{\inner}[2]{\langle #1,#2\rangle}
\newcommand{\sinner}[2]{\langle #1,#2\rangle_s}
\newcommand{\Hyp}{\eqref{eq:hyp}}
\newcommand{\vv}[1]{\mathbf{#1}}
\newcommand{\Dcode}{\mathcal{D}}
\newcommand{\cJ}{\mathcal{J}}
\newcommand{\St}{\mathrm{St}}
\DeclareMathOperator{\Tr}{Tr}
\newcommand{\Ttr}{\mathcal{T}}
\newif\ifshowchanges
\showchangesfalse
\newcommand{\nb}[1]{\ifshowchanges\textcolor{red}{#1}\else#1\fi}
\DeclareMathOperator{\N}{N}
\DeclareMathOperator{\rk}{rank}
\DeclareMathOperator{\ev}{ev}
\DeclareMathOperator{\wt}{wt}
\DeclareMathOperator{\diag}{diag}
\DeclareMathOperator{\GL}{GL}

\title[Steane-like enlargements without self-orthogonality]{Steane-like enlargements without self-orthogonality via the symplectic product}

\author[C. Galindo, F. Hernando and R. Sastriques-Guardiola]{Carlos Galindo, Fernando Hernando and Ra\'ul Sastriques-Guardiola}
\address{Instituto Universitario de Matem\'aticas y Aplicaciones de Castell\'on and
Departamento de Matem\'aticas, Universitat Jaume I, Campus de Riu Sec, 12071
Castell\'o (Spain)}
\email{galindo@uji.es, carrillf@uji.es, rsastriq@uji.es}

\thanks{{\it Acknowledgments:} The first two authors were partially funded by
MICIU/\allowbreak AEI/\allowbreak 10.13039/\allowbreak 501100011033 and by
``ERDF, UE'' (grant PID2022-138906NB-C22).}
\thanks{{\it ORCID:} 0000-0002-3908-4462 (C.~Galindo), 0000-0002-9758-2152
(F.~Hernando), 0000-0002-1756-4692 (R.~Sastriques-Guardiola).}

\begin{document}

\begin{abstract}
Steane's enlargement of CSS codes produces stabilizer codes from two \nb{$q$-ary} linear
codes $C_2\subseteq C$ such that $C_2$ contains its Euclidean dual. We show
that this requirement can be weakened to $C^{\perp}\subseteq C_2\subseteq C$,
keeping the generator matrix of Steane's enlargement and its bound on the
minimum distance, provided that the square matrix $A_1$ of the construction
satisfies a symmetry condition with respect to a symmetric matrix $J_F$
determined by the codes. The existence of such a matrix $A_1$ without
eigenvalues in \nb{the finite field} $\mathbb{F}_q$ \nb{with $q$ elements} reduces to the following problem: given a
symmetric matrix $J$, find a matrix $X$ without eigenvalues in $\mathbb{F}_q$
such that $XJ=JX^{t}$. We solve it completely, with explicit solutions based
on trace forms of finite fields.

\nb{Applying our} construction to binary cyclic
codes, we obtain pure stabilizer codes with parameters $[[127,41,16]]_2$,
$[[127,90,8]]_2$ and $[[255,213,8]]_2$, among others, whose minimum distances
exceed by one the lower bounds of Grassl's tables.
\end{abstract}

\maketitle

\section{Introduction}

Quantum error-correcting codes protect quantum information against
decoherence and other quantum noise \cite{ShorS,95kkk}. Stabilizer codes form
the best-known class of quantum codes, because they can be described by means
of classical codes \cite{Calderbank,Gottesman,AK,Ketkar}.

Let us briefly recall them{.} {See} \cite{AK,Ketkar} for details.
\nb{Throughout this paper, $q$ is a power of a prime $p$, $\fq$ is the finite
field with $q$ elements, and $\fq^{\times}=\fq\setminus\{0\}$.} \nb{Let}
$\zeta\in\mathbb{C}$ be a primitive $p$th root
of unity\nb{, and recall that a} $q$-ary quantum code of length $n$ is a \nb{vector} subspace of
$\mathbb{C}^{q^n}=\mathbb{C}^{q}\otimes\cdots\otimes\mathbb{C}^{q}$. By
tensoring generalized Pauli matrices acting on $\mathbb{C}^{q}$, one obtains
error operators ${\mathcal{E}}(\vv{a},\vv{b})$, $(\vv{a}\mid\vv{b})\in\mathbb{F}_q^{2n}$,
which form a nice error basis of the space of linear operators on
$\mathbb{C}^{q^n}$, and the error group
${\mathcal{G}_n}=\{\zeta^{{j}}{\mathcal{E}}(\vv{a},\vv{b}):(\vv{a}\mid\vv{b})\in\mathbb{F}_q^{2n},\ 0\leq{j}\leq p-1\}$.
The weight of an error $\zeta^{{j}}{\mathcal{E}}(\vv{a},\vv{b})$ is the symplectic
weight $\wt_s(\vv{a}\mid\vv{b})=|\{i:(a_i,b_i)\neq(0,0)\}|$, where $|S|$
denotes the cardinality of a finite set $S$. A \emph{stabilizer code} is a
common eigenspace
\[
Q=\bigcap_{{\mathcal{E}\in\mathcal{S}}}\{\vv{v}\in\mathbb{C}^{q^n}:{\mathcal{E}}\vv{v}={\psi(\mathcal{E})}\vv{v}\},
\]
where ${\mathcal{S}}$ is a commutative subgroup of ${\mathcal{G}_n}$ and ${\psi}$ is a character of
${\mathcal{S}}$. The code $Q$ has minimum distance $d$ if it detects all the errors of
${\mathcal{G}_n}$ of weight less than $d$ but not some error of weight $d$, and it is an
$[[n,k,d]]_q$ code if, in addition, $\dim Q=q^{k}$. Finally, $Q$ is
\emph{pure} if ${\mathcal{S}}$ contains no nonscalar element of weight less than $d${{.}
{More} generally, $Q$ is \emph{pure to} a positive integer $t$ if
$\mathcal{S}$ contains no nonscalar element of weight less than $t$}.

Stabilizer codes are determined by classical codes as follows
\cite{AK}, \cite[Theorem~13]{Ketkar}: a stabilizer code of length $n$,
dimension $K$ and minimum distance $d$ exists if and only if there is an
additive code ${\mathcal{C}}\subseteq\mathbb{F}_q^{2n}$ with $|{\mathcal{C}}|=q^{n}/K$ that is
contained in its dual with respect to the trace-symplectic form and such
that, if $K>1$, the minimum symplectic weight of the vectors of this dual
that do not lie in ${\mathcal{C}}$ is $d$. If ${\mathcal{C}}$ is $\mathbb{F}_q$-linear, its dual with
respect to the trace-symplectic form coincides with its dual ${\mathcal{C}}^{\perp_s}$
with respect to the symplectic form
$\sinner{(\vv{a}\mid\vv{b})}{(\vv{c}\mid\vv{d})}=\inner{\vv{a}}{\vv{d}}-\inner{\vv{b}}{\vv{c}}$,
because ${\mathcal{C}}$ is closed under multiplication by scalars and the trace of
$\mathbb{F}_q$ over $\mathbb{F}_p$ is a nonzero linear form. Hence, writing
$D={\mathcal{C}}^{\perp_s}$, every $\mathbb{F}_q$-linear code
$D\subseteq\mathbb{F}_q^{2n}$ of dimension $n+\kappa$, with $\kappa>0$, such
that $D^{\perp_s}\subseteq D$ gives an $[[n,\kappa,\delta]]_q$ stabilizer
code with $\delta=\wt_s(D\setminus D^{\perp_s})\geq\wt_s(D)$
(Theorem~\ref{teo:stabilizer}). The simplest instance \nb{of this
construction} is the
Calderbank--Shor--Steane (CSS) construction \cite{20kkk,95kkk} \nb{with only
one code. It considers an} $[n,k,d]_q$ linear code \nb{$C$} with
$C^{\perp}\subseteq C$, \nb{and} then $D=C\times C$ gives
an $[[n,2k-n,\geq d]]_q$ stabilizer code.

Steane showed that CSS codes can be enlarged \cite{Steane-enl}, and his
construction was extended to arbitrary finite fields by Hamada \cite{Hamada}
and by Ling, Luo and Xing \cite{Chao}. Let $C_2\subseteq C$ be linear codes
of length $n$, with dimensions $k_2$ and $k$ and minimum distances $d_2$ and
$d$, such that $C_2^{\perp}\subseteq C_2$ and $k\geq k_2+2$. Write
$C=C_1\oplus C_2$, and let $G_1$ and $G_2$ be generator matrices of $C_1$ and
$C_2$. Steane's enlargement takes as $D$ the code $\St(G_1,A_1;G_2)$
generated by the rows of
\[
\begin{pmatrix}G_1 & A_1G_1\\ G_2 & 0\\ 0 & G_2\end{pmatrix},
\]
where $A_1$ is a square matrix without eigenvalues in
$\mathbb{F}_q$. It gives a stabilizer code with parameters
\[
\Bigl[\Bigl[\,n,\;k+k_2-n,\;\geq\min\Bigl\{d_2,\Bigl\lceil\tfrac{q+1}{q}\,d\Bigr\rceil\Bigr\}\Bigr]\Bigr]_q ,
\]
whose dimension is larger than that of the CSS code
$[[n,2k_2-n,\geq d_2]]_q$ given by $C_2$. We give more details on this
construction in Remark~\ref{rem:steane}. Steane-like enlargements have been
combined with $\cJ$-affine variety codes and their subfield-subcodes
\cite{galindo-hernando,QINP,QINP2}, and a different Steane-like enlargement
was introduced in \cite[Theorem~3]{QINP}.

In this paper, we show that the hypothesis $C_2^{\perp}\subseteq C_2$ can be
weakened to $C^{\perp}\subseteq C_2\subseteq C$. We keep the code
$\St(G_1,A_1;G_2)$, and Steane's counting argument still gives the above
bound on its minimum symplectic weight, but now $\St(G_1,A_1;G_2)$ need not
be dual-containing. We prove that it is dual-containing if and only if
$J_FA_1$ is symmetric, where $J_F=FF^{t}$ and the rows of $F$ are vectors of
$C_2^{\perp}$ such that $FG_1^{t}$ is the identity matrix
(Proposition~\ref{pro:exact-adapted}).

Consequently, the suitable matrices $A_1$ are
the transposes of the solutions of the following problem, which we denote by
$\mathcal{P}(J)$: given a symmetric matrix $J$, find the matrices $X$
without eigenvalues in $\mathbb{F}_q$ such that $XJ=JX^{t}$. In
Section~\ref{sec:single}, we solve this problem completely. If $J$ has
size $r$ and rank $\rho$, and $s=r-\rho$ is its nullity, that is, the
dimension of its left kernel, $\mathcal{P}(J)$ has a solution if and only
if $\rho\neq1$, $s\neq1$ and, when $q$ is even and $\rho=2$, $J$ is not
alternating (Theorem~\ref{teo:singular}){.} {Moreover,} we describe all the
solutions and give explicit ones, by means of trace forms of finite fields
and companion matrices. Since the rank and the nullity of $J_F$, and whether
it is alternating, can be read off from the codes (Lemma~\ref{lem:JF}), we
obtain an exact criterion for the existence of suitable matrices $A_1$ and
the corresponding stabilizer codes (Theorem~\ref{teo:existence}).

We also
place this construction in a more general framework: for linear codes $C$
and $C_2$ with $C^{\perp}\subseteq C_2$ and an arbitrary square matrix $A$,
we characterize when the code $\Dcode(G,A;G_2)$ generated by the rows of
$(G\mid AG)$ and $(0\mid G_2)$ is dual-containing
(Theorem~\ref{teo:criterion}), we determine the matrices $A$ to which
Steane's counting argument applies (Proposition~\ref{pro:steaneargument}),
and we explain why we may assume the inclusion $C_2\subseteq C$
(Proposition~\ref{pro:withoutC2} and Remark~\ref{rem:whyhyp}). {In
Remark~\ref{rem:GHM}, we explain how $\St(G_1,A_1;G_2)$ relates to the
Steane enlargement of entanglement-assisted quantum error-correcting codes
introduced in \cite{GHM-EA}.}

As an application, we consider binary cyclic codes, described as
subfield-subcodes of univariate $\cJ$-affine variety codes
\cite{galindo-hernando,QINP}. When $C$, $C_1$ and $C_2$ are built from the
minimal cyclic codes given by the cyclotomic cosets, all the data required by our construction can be computed from
the cyclotomic cosets (Lemma~\ref{lem:choice}). The advantage of our
construction over Steane's enlargement of cyclic codes is that $C_2$ need not
contain its dual: this allows the run of consecutive exponents that bounds
the minimum distance of $C_2$ through the BCH bound to contain $0$, which is
impossible when $C_2$ contains its dual.

As a consequence, we obtain pure stabilizer codes with parameters
\[
[[127,41,16]]_2,\ \,[[127,40,16]]_2,\ \,[[127,90,8]]_2,\ \,[[127,89,8]]_2,\ \,[[255,213,8]]_2\ \text{and}\ [[255,212,8]]_2.
\]
\nb{By} the propagation rules of
\cite[Theorem~6]{Calderbank}, \nb{we also obtain} codes with parameters $[[254,214,\geq7]]_2$
and $[[254,213,\geq7]]_2$. Table~\ref{tab:comparison}, in
Section~\ref{sec:comparison}, compares these eight codes with two
benchmarks: the lower bounds on the minimum distance given in the online
tables of Grassl \cite{codetables-qecc} for the same length and dimension,
and, for the codes with $d\geq5$ and $d_2\geq8$, the codes given by Steane's
enlargement of narrow-sense BCH codes with the same bounds on the minimum
distances of $C$ and $C_2$. The minimum
distance of each of our codes exceeds the former bound by one. Moreover, the codes
$[[127,90,8]]_2$ and $[[255,213,8]]_2$ have larger dimension than the codes
$[[127,85,\geq8]]_2$ and $[[255,207,\geq8]]_2$ given by {Steane's enlargement of}
{BCH codes}. For our codes of length $127$, a cyclotomic coset
has to be split between $C_1$ and $C_2$, because otherwise the rank of $J_F$
equals one, which forces an eigenvalue in $\mathbb{F}_2$ whatever the choice
of $A_1$.

The paper is organized as follows. Section~\ref{sec:single} solves
Problem~$\mathcal{P}(J)$. Section~\ref{sec:construction} introduces the codes
$\Dcode(G,A;G_2)$ and $\St(G_1,A_1;G_2)$, studies when they are
dual-containing and which distance bound Steane's argument gives, and, under
the inclusions $C^{\perp}\subseteq C_2\subseteq C$, characterizes the
existence of suitable matrices $A_1$. Section~\ref{sec:jaffine} applies these
results to binary cyclic codes, works out the code $[[127,90,8]]_2$ step by
step, presents the new codes and compares them with other constructions.

\section{\texorpdfstring{The $\mathcal{P}(J)$ problem}{The P(J) problem}}\label{sec:single}

Let $J$ be a symmetric matrix over $\fq$. In this section, we determine when
there exists a matrix $X$ without eigenvalues in $\fq$ such that
$XJ=JX^{t}$, we describe all such matrices, and we show how to construct them
explicitly. We formulate this question as Problem~\ref{prob:PJ} below, and
Theorem~\ref{teo:singular} gives its complete solution. In
Section~\ref{sec:construction}, this result decides whether our construction
of stabilizer codes can be carried out.

We begin by fixing some notation. Vectors are row vectors, and they are
written in boldface{, and} $\vv{0}$ {denotes} the zero vector. We denote by
$\fq^{a\times b}$ the set of $a\times b$ matrices over $\fq$, by
$\M_r(\fq)=\fq^{r\times r}$ the set of square matrices of size $r$, and by
$\GL_r(\fq)$ the group of nonsingular matrices of $\M_r(\fq)$. Square
matrices of size $0$ (empty matrices) are allowed. We write $I_r$ and $0_r$
for the identity and the zero matrices of size $r$, $\diag(M_1,\dots,M_t)$
for the block diagonal matrix with diagonal blocks $M_1,\dots,M_t$, $M^{t}$
for the transpose of a matrix $M$, $M^{-t}$ for $(M^{-1})^{t}$, and $\rk M$
for the rank of $M$. The \emph{left kernel} of $M\in\fq^{a\times b}$ is the
subspace $\{\vv{x}\in\fq^{a}:\vv{x}M=\vv{0}\}$, whose dimension is
$a-\rk M$.

For $M\in\M_r(\fq)$, we denote by $\chi_M(x)=\det(xI_r-M)$ its
characteristic polynomial, and we say that $M$ \emph{has no eigenvalues in
$\fq$} if $\chi_M$ has no roots in $\fq${.} {By} convention, the empty matrix has
no eigenvalues. Since $\chi_{M^{t}}=\chi_M$ and $\chi_{PMP^{-1}}=\chi_M$ for
every $P\in\GL_r(\fq)$, this property is preserved by transposition and by
similarity. If $M$ is block upper (or lower) triangular, then $\chi_M$ is the
product of the characteristic polynomials of its diagonal blocks, and therefore $M$ has
no eigenvalues in $\fq$ if and only if none of its diagonal blocks has. A
$1\times1$ matrix $(a)$ always has the eigenvalue $a$.

Two matrices $J,J'\in\M_r(\fq)$ are \emph{congruent} if $J'=PJP^{t}$ for
some $P\in\GL_r(\fq)$. Congruent matrices have the same rank, and a matrix
congruent to a symmetric matrix is symmetric.

Assume now that $q$ is even, that is, that $\fq$ has characteristic two. A
symmetric matrix $J$ is called \emph{alternating} if all its diagonal entries
vanish. For every $\vv{x}=(x_1,\dots,x_r)\in\fq^{r}$, we have
$\vv{x}J\vv{x}^{t}=\sum_{i}J_{ii}x_i^{2}$, because the terms $J_{ij}x_ix_j$
and $J_{ji}x_jx_i$, $i\neq j$, cancel each other. Taking for $\vv{x}$ the
vectors of the canonical basis \nb{of $\fq^{r}$}, we deduce that
\begin{equation}\label{eq:alternating}
J\text{ is alternating}\iff\vv{x}J\vv{x}^{t}=0\ \text{ for every }\vv{x}.
\end{equation}
Since $\vv{x}(PJP^{t})\vv{x}^{t}=(\vv{x}P)J(\vv{x}P)^{t}$, it follows that a
matrix congruent to an alternating matrix is alternating.

The problem that we study is the following one.

\begin{prob}\label{prob:PJ}
Given a symmetric matrix $J\in\M_r(\fq)$, find the matrices
$X\in\M_r(\fq)$ such that
\[
XJ=JX^{t}\qquad\text{and}\qquad X\text{ has no eigenvalues in }\fq .
\]
We denote this problem by $\mathcal{P}(J)$, and we call such a matrix $X$ a
\emph{solution} of $\mathcal{P}(J)$.
\end{prob}

The condition $XJ=JX^{t}$ has a simple meaning. Let
$b_J\colon\fq^{r}\times\fq^{r}\to\fq$ be the symmetric bilinear form
$b_J(\vv{x},\vv{y})=\vv{x}J\vv{y}^{t}$, whose Gram matrix in the canonical
basis is $J$. Since $b_J(\vv{x}X,\vv{y})=\vv{x}XJ\vv{y}^{t}$ and
$b_J(\vv{x},\vv{y}X)=\vv{x}JX^{t}\vv{y}^{t}$, we have $XJ=JX^{t}$ if and only
if $b_J(\vv{x}X,\vv{y})=b_J(\vv{x},\vv{y}X)$ for all
$\vv{x},\vv{y}\in\fq^{r}$, that is, if and only if the linear map
$\vv{x}\mapsto\vv{x}X$ is \emph{self-adjoint} with respect to $b_J$. Thus,
$\mathcal{P}(J)$ asks for the self-adjoint linear maps with respect to $b_J$
that have no eigenvalues in $\fq$. If $r=0$, the empty matrix is a solution of
$\mathcal{P}(J)$, whereas, if $r=1$, the problem has no solution, whatever
$J$ is.

The main result of this section is the following theorem. It shows that the
solvability of $\mathcal{P}(J)$ only depends on the rank $\rho$ of $J$, on
$s=r-\rho$ and, when $q$ is even, on whether $J$ is alternating.

\begin{teo}\label{teo:singular}
Let $J\in\M_r(\fq)$ be a symmetric matrix of rank $\rho$, and let
$s=r-\rho$. Then, $\mathcal{P}(J)$ has a solution if and only if the
following three conditions hold:
\begin{enumerate}[label=\textup{(\alph*)}]
\item $\rho\neq1$;
\item $s\neq1$;
\item if $q$ is even and $\rho=2$, then $J$ is not alternating.
\end{enumerate}
Moreover, if $J=\diag(J_0,0_s)$, where $J_0\in\M_\rho(\fq)$ is nonsingular,
then the solutions of $\mathcal{P}(J)$ are the matrices
\[
X=\begin{pmatrix}X_{11}&X_{12}\\ 0&X_{22}\end{pmatrix},
\qquad X_{11}\in\M_\rho(\fq),\quad X_{12}\in\fq^{\rho\times s},\quad
X_{22}\in\M_s(\fq),
\]
such that $X_{11}$ is a solution of $\mathcal{P}(J_0)$ and $X_{22}$ has no
eigenvalues in $\fq$.
\end{teo}

The rest of this section is devoted to the proof of
Theorem~\ref{teo:singular}, which proceeds in three steps. In
Section~\ref{sec:congruence}, we show that the solutions of $\mathcal{P}(J)$
behave well under congruence (Lemma~\ref{lem:congruence}), so that $J$ can be
replaced by a canonical form (Proposition~\ref{pro:classification}). In
Section~\ref{sec:nonsingular}, we solve $\mathcal{P}(J)$ when $J$ is
nonsingular: if $q$ is odd, or if $q$ is even and $J$ is not alternating, we
use trace forms of finite fields (Theorem~\ref{teo:trace}){.} {If} $q$ is even
and $J$ is alternating, there is no solution in size two
(Proposition~\ref{pro:alt2}), and we give an explicit solution in larger
sizes (Theorem~\ref{teo:alternating}). Corollary~\ref{cor:nonsingular}
collects these results. Finally, in Section~\ref{sec:singularcase}, we reduce
the singular case to the nonsingular one (Lemma~\ref{lem:block}) and prove
Theorem~\ref{teo:singular}.

\subsection{Reduction to canonical forms}\label{sec:congruence}

Our first lemma shows that replacing $J$ by a congruent matrix $PJP^{t}$
replaces the solutions of $\mathcal{P}(J)$ by their conjugates by $P$.
Therefore, to solve $\mathcal{P}(J)$, we may replace $J$ by any congruent
matrix.

\begin{lem}\label{lem:congruence}
Let $J\in\M_r(\fq)$ be symmetric, let $P\in\GL_r(\fq)$ and let
$J'=PJP^{t}$. Then, a matrix $X\in\M_r(\fq)$ is a solution of
$\mathcal{P}(J)$ if and only if $PXP^{-1}$ is a solution of
$\mathcal{P}(J')$. In particular, $\mathcal{P}(J)$ has a solution if and
only if $\mathcal{P}(J')$ has a solution.
\end{lem}

\begin{proof}
Let $X'=PXP^{-1}$. Then, $X'J'=PXP^{-1}PJP^{t}=P(XJ)P^{t}$ and
$J'X'^{t}=PJP^{t}P^{-t}X^{t}P^{t}=P(JX^{t})P^{t}$. Since $P$ is nonsingular,
$X'J'=J'X'^{t}$ if and only if $XJ=JX^{t}$. Moreover, $X'$ and $X$ are
similar, and hence $X'$ has no eigenvalues in $\fq$ if and only if $X$ has none.
\end{proof}

We now recall canonical forms of symmetric matrices up to congruence. The
\emph{radical} of a symmetric matrix $J\in\M_r(\fq)$ is its left kernel
$\operatorname{rad}J=\{\vv{x}\in\fq^{r}:\vv{x}J=\vv{0}\}$, that is, the set
of vectors $\vv{x}$ such that $b_J(\vv{x},\vv{y})=0$ for every
$\vv{y}\in\fq^{r}$. Its dimension is $r-\rk J$. For $r\geq1$, let
\[
{\Pi_r}=
\begin{pmatrix}
0 & 0 & \cdots & 0 & 1\\
0 & 0 & \cdots & 1 & 0\\
\vdots & \vdots & \iddots & \vdots & \vdots\\
0 & 1 & \cdots & 0 & 0\\
1 & 0 & \cdots & 0 & 0
\end{pmatrix}\in\M_r(\fq),
\]
{whose $(i,j)$ entry is $1$ if $i+j=r+1$ and $0$ otherwise.} The matrix ${\Pi_r}$ is symmetric and
${\Pi_r}^{2}=I_r${.} {Right} multiplication by ${\Pi_r}$ reverses the order of the
columns of a matrix, and left multiplication by ${\Pi_r}$ reverses the order of
its rows. If $r$ is even, the diagonal entries of ${\Pi_r}$ vanish, and thus ${\Pi_r}$ is
alternating when $q$ is even.

{The next proposition collects the facts on congruence that we need.
All of them follow from the canonical forms of symmetric matrices over finite
fields given in \cite[Theorem~6.30]{LecturesFields}. Each canonical form there
has the shape $\diag(J_0,0_s)$ with $J_0$ nonsingular, which gives the first
claim of (a). The second claim of (a), which concerns even $q$, holds because
a matrix congruent to an alternating matrix is alternating, as noted after
\eqref{eq:alternating}, and $\diag(J_0,0_s)$ is alternating if and only if
$J_0$ is alternating. Statement (b) follows from
\cite[Theorem~6.30(i)]{LecturesFields}, because congruence multiplies the
determinant by a nonzero square. Finally, (c) follows from
\cite[Theorem~6.30(ii) and (iii)]{LecturesFields}, because $\fq$ is a perfect
field when $q$ is even, and $\diag(\Pi_2,\dots,\Pi_2)$ is congruent to
$\Pi_r$ by a permutation of the canonical basis.}

\begin{pro}\label{pro:classification}
Let $J\in\M_r(\fq)$ be a symmetric matrix of rank $\rho$, and let
$s=r-\rho=\dim\operatorname{rad}J$. Then, the following statements hold.
\begin{enumerate}[label=\textup{(\alph*)}]
\item The matrix $J$ is congruent to $\diag(J_0,0_s)$ for some nonsingular
symmetric matrix $J_0\in\M_\rho(\fq)$. If, in addition, $q$ is even, then
$J$ is alternating if and only if $J_0$ is alternating.
\item Assume that $q$ is odd. Two nonsingular symmetric matrices
$J_0,J_0'\in\M_\rho(\fq)$ are congruent if and only if $\det J_0'/\det J_0$
is a square in $\fq^{\times}$.
\item Assume that $q$ is even and that $J$ is nonsingular. If $J$ is not
alternating, then $J$ is congruent to $I_r$. If $J$ is alternating, then $r$
is even and $J$ is congruent to ${\Pi_r}$.
\end{enumerate}
\end{pro}

\subsection{The nonsingular case}\label{sec:nonsingular}

In this subsection, we solve $\mathcal{P}(J)$ for nonsingular matrices $J$.
When $q$ is odd, or when $q$ is even and $J$ is not alternating, the
solutions come from trace forms of finite field extensions, whose definition
and basic properties we now recall {(}see, e.g., \cite[Section~1.1]{LecturesFields}
and \cite[Chapter~2]{LN}{)}.

Let $r\geq1$ and let $\mathbb{L}=\mathbb{F}_{q^{r}}$ be the extension of
degree $r$ of $\fq$. We denote by $\mathbb{L}^{\times}=\mathbb{L}\setminus\{0\}$
its multiplicative group, which is cyclic of order $q^{r}-1$. The map
$x\mapsto x^{q}$ is an automorphism of the field $\mathbb{L}$ whose fixed
points are the elements of $\fq$, and $x^{q^{r}}=x$ for every
$x\in\mathbb{L}$. The \emph{trace} and the \emph{norm} of $\mathbb{L}$ over
$\fq$ are the maps
\[
\Tr\colon\mathbb{L}\to\fq,\quad \Tr(x)=\sum_{i=0}^{r-1}x^{q^{i}},
\qquad\text{and}\qquad
\N\colon\mathbb{L}^{\times}\to\fq^{\times},\quad
\N(x)=\prod_{i=0}^{r-1}x^{q^{i}}=x^{(q^{r}-1)/(q-1)}.
\]
For $\lambda\in\mathbb{L}^{\times}$, the \emph{trace form} defined by
$\lambda$ is the map
\[
b_\lambda\colon\mathbb{L}\times\mathbb{L}\to\fq,\qquad
b_\lambda(x,y)=\Tr(\lambda xy).
\]

\begin{lem}\label{lem:tracenorm}
With the above notation, the following statements hold.
\begin{enumerate}[label=\textup{(\alph*)}]
\item The trace is a well-defined, $\fq$-linear and surjective map.
\item The norm is a well-defined, surjective group homomorphism.
\item For every $\lambda\in\mathbb{L}^{\times}$, $b_\lambda$ is a symmetric
$\fq$-bilinear form, and it is nondegenerate, that is, if $x\in\mathbb{L}$
satisfies $b_\lambda(x,y)=0$ for every $y\in\mathbb{L}$, then $x=0$.
\item If $q$ is even, then $\Tr(x^{2})=\Tr(x)^{2}$ for every $x\in\mathbb{L}$.
\end{enumerate}
\end{lem}

Statements (a) and (b) are
\cite[Theorems~1.9(i) and 1.10(i)]{LecturesFields}. For $\lambda=1$,
statement (c) is \cite[Exercise~1.4(i)]{LecturesFields}, and the general case
follows because $b_\lambda(x,y)=b_1(\lambda x,y)$ and the map
$x\mapsto\lambda x$ is a bijection of $\mathbb{L}$. Finally, (d) holds
because $x\mapsto x^{2}$ is additive in characteristic two.

\medskip
We now fix a basis of $\mathbb{L}$ and compute matrices. Let
${h}=x^{r}+{h}_{r-1}x^{r-1}+\cdots+{h}_1x+{h}_0\in\fq[x]$ be a monic irreducible
polynomial of degree $r$, which exists because the minimal polynomial over
$\fq$ of a generator of $\mathbb{L}^{\times}$ has degree $r$
\cite[Chapter~2]{LN}, and let $\theta\in\mathbb{L}$ be a root of ${h}$. Then,
$1,\theta,\dots,\theta^{r-1}$ is a basis of $\mathbb{L}$ over $\fq$, and we
denote by ${\eta}\colon\mathbb{L}\to\fq^{r}$ the coordinate map in this
basis, that is, ${\eta}\bigl(\sum_{i=0}^{r-1}a_i\theta^{i}\bigr)=(a_0,\dots,a_{r-1})$.
It is an isomorphism of $\fq$-vector spaces. The \emph{Gram matrix} of
$b_\lambda$ in this basis is
\[
B_\lambda=\bigl(\Tr(\lambda\theta^{i+j})\bigr)_{0\leq i,j\leq r-1}\in\M_r(\fq),
\]
so that $b_\lambda(x,y)={\eta}(x)B_\lambda{\eta}(y)^{t}$ for all
$x,y\in\mathbb{L}$.
By Lemma~\ref{lem:tracenorm}(c), $B_\lambda$ is symmetric and nonsingular.

Our next result solves $\mathcal{P}(J)$ when $J$ is nonsingular and either
$q$ is odd or $q$ is even and $J$ is not alternating. The idea is that
{multiplication by $\theta$ is self-adjoint for every trace form
$b_\lambda$ and has no eigenvalues in $\fq$,} and that every such matrix $J$ is congruent
to some Gram matrix $B_\lambda$. The latter fact also follows from
Proposition~\ref{pro:classification}{.} {We} include the argument because it
gives explicit solutions.

\begin{teo}\label{teo:trace}
Let $J\in\M_r(\fq)$ be a nonsingular symmetric matrix with $r\geq2$, and
assume that either $q$ is odd, or $q$ is even and $J$ is not alternating.
Then, $\mathcal{P}(J)$ has a solution. More precisely, let $M\in\M_r(\fq)$
be the companion matrix
\[
M=\begin{pmatrix}
0&1&0&\cdots&0\\
0&0&1&\cdots&0\\
\vdots&\vdots&&\ddots&\vdots\\
0&0&0&\cdots&1\\
-{h}_0&-{h}_1&-{h}_2&\cdots&-{h}_{r-1}
\end{pmatrix}
\]
of ${h}$. Then, there exists $\lambda\in\mathbb{L}^{\times}$ such that
$J=PB_\lambda P^{t}$ for some $P\in\GL_r(\fq)$, and, for any such $\lambda$
and $P$, the matrix $PMP^{-1}$ is a solution of $\mathcal{P}(J)$. If $q$ is
even, one can take $\lambda=1$.
\end{teo}

\begin{proof}
We first show that $M$ is a solution of $\mathcal{P}(B_\lambda)$ for every
$\lambda\in\mathbb{L}^{\times}$. {Since $M$ is the companion matrix of
$h$, its characteristic polynomial is $h$ (see, e.g., \cite[Lemma~2.5]{Chao}). As $h$ is irreducible of
degree $r\geq2$, it has no roots in $\fq$, and $M$ has no eigenvalues in
$\fq$.} {Moreover, the $i$th row of $M$, $0\leq i\leq r-1$, is
$\eta(\theta^{i+1})$, since $\theta^{r}=-\sum_{j}h_j\theta^{j}${.} {Hence,}
$\eta(\theta x)=\eta(x)M$ for every $x\in\mathbb{L}$. Therefore, for all
$x,y\in\mathbb{L}$,
\[
\eta(x)MB_\lambda\eta(y)^{t}=b_\lambda(\theta x,y)=\Tr(\lambda\theta xy)
=b_\lambda(x,\theta y)=\eta(x)B_\lambda M^{t}\eta(y)^{t},
\]
and, since $\eta$ is bijective, $MB_\lambda=B_\lambda M^{t}$. This proves our
claim.} Now, if $J=PB_\lambda P^{t}$ with $P\in\GL_r(\fq)$, then
Lemma~\ref{lem:congruence} shows that $PMP^{-1}$ is a solution of
$\mathcal{P}(J)$.

It remains to find $\lambda$ such that $B_\lambda$ is
congruent to $J$.

Assume that $q$ is odd. For $\lambda\in\mathbb{L}^{\times}$, let
$\Lambda\in\M_r(\fq)$ be the matrix such that
${\eta}(\lambda x)={\eta}(x)\Lambda$ for every $x\in\mathbb{L}$. Since
$b_\lambda(x,y)=b_1(\lambda x,y)$, we have
${\eta}(x)B_\lambda{\eta}(y)^{t}={\eta}(x)\Lambda B_1{\eta}(y)^{t}$ for all
$x,y$, and hence $B_\lambda=\Lambda B_1$. The matrix $\Lambda$ is the transpose of the matrix of the
$\fq$-linear map $x\mapsto\lambda x$ in the basis
$1,\theta,\dots,\theta^{r-1}$, and hence
$\det\Lambda=\N(\lambda)$ (see \cite[Theorem~1.14]{LecturesFields} or \cite[Theorem~7.1.1]{roman2013field}).
Therefore, $\det B_\lambda=\N(\lambda)\det B_1$. Since $\det J$ and $\det B_1$ are
nonzero and $\N$ is surjective by Lemma~\ref{lem:tracenorm}(b), there exists
$\lambda\in\mathbb{L}^{\times}$ with $\N(\lambda)=\det J/\det B_1$, that is,
with $\det B_\lambda=\det J$. By
Proposition~\ref{pro:classification}(b), $B_\lambda$ and $J$ are congruent.

Assume that $q$ is even. By Lemma~\ref{lem:tracenorm}(a) and (d), there
exists $x\in\mathbb{L}$ with $b_1(x,x)=\Tr(x^{2})=\Tr(x)^{2}\neq0$, that is,
with ${\eta}(x)B_1{\eta}(x)^{t}\neq0$. By \eqref{eq:alternating}, $B_1$ is not
alternating. By Proposition~\ref{pro:classification}(c), both $B_1$ and $J$
are congruent to $I_r$, hence to each other, and we may take $\lambda=1$.
\end{proof}

In characteristic two, nonsingular alternating matrices of size two are an
obstruction, as the following result shows.

\begin{pro}\label{pro:alt2}
Let $q$ be even and let $J\in\M_2(\fq)$ be a nonsingular alternating
matrix. Then, $\mathcal{P}(J)$ has no solution.
\end{pro}

\begin{proof}
By Proposition~\ref{pro:classification}(c) and Lemma~\ref{lem:congruence},
we may assume that $J={\Pi_2}$. Writing
$X=\left(\begin{smallmatrix}a&b\\ c&d\end{smallmatrix}\right)$, the equation
$X{\Pi_2}={\Pi_2}X^{t}$ reads
$\left(\begin{smallmatrix}b&a\\ d&c\end{smallmatrix}\right)=
\left(\begin{smallmatrix}b&d\\ a&c\end{smallmatrix}\right)$, and thus $d=a$ and
$\chi_X(x)=x^{2}+a^{2}+bc$. In characteristic two, the map $x\mapsto x^{2}$
is an injective field homomorphism of the finite field $\fq$, hence bijective, and thus $a^{2}+bc=e^{2}$ for some $e\in\fq$. Therefore,
$\chi_X(x)=(x+e)^{2}$ has the root $e$, and $X$ is not a solution of
$\mathcal{P}({\Pi_2})$.
\end{proof}

For larger nonsingular alternating matrices, however, $\mathcal{P}(J)$ has
a solution, which we now give explicitly. Recall that, by
Proposition~\ref{pro:classification}(c), the size of such a matrix is even.

\begin{teo}\label{teo:alternating}
Let $q$ be even and let $J\in\M_r(\fq)$ be a nonsingular alternating
matrix with $r\geq4$. Then, $\mathcal{P}(J)$ has a solution. More precisely,
let $b\in\fq^{\times}$, let $f\colon\fq\to\fq$ be the map
$f(x)=x^{r-2}(x^{2}+b^{2})$, \nb{and $a\in\fq\setminus f(\fq)$. Let}
\[
{\Xi}=\begin{pmatrix}
b & 1 & 0 & \cdots & 0\\
0 & 0 & 1 & \cdots & 0\\
\vdots & \vdots & & \ddots & \vdots\\
0 & 0 & 0 & \cdots & 1\\
a & 0 & 0 & \cdots & b
\end{pmatrix}\in\M_r(\fq).
\]
Then, ${\Xi}$ is a solution of $\mathcal{P}({\Pi_r})$ and, if $J=P{\Pi_r}P^{t}$ with
$P\in\GL_r(\fq)$, then $P{\Xi}P^{-1}$ is a solution of $\mathcal{P}(J)$.
\end{teo}

\begin{proof}
The element $a$ exists, because $f(0)=f(b)=0$ with $b\neq0$, and hence the map $f$
on the finite set $\fq$ is not injective and, therefore, not surjective. Right
multiplication by ${\Pi_r}$ reverses the order of the columns of ${\Xi}$, and thus the
nonzero entries of ${\Xi\Pi_r}$ are $b$ at the positions $(1,r)$ and $(r,1)$, $1$
at the positions $(i,r-i)$, $1\leq i\leq r-1$, and $a$ at the position
$(r,r)$. Hence, ${\Xi\Pi_r}$ is symmetric, that is, ${\Xi\Pi_r}=({\Xi\Pi_r})^{t}={\Pi_r\Xi^{t}}$.

To compute $\chi_{{\Xi}}(x)=\det(xI_r-{\Xi})$, recall that $-1=1$ in $\fq$. The first
column of $xI_r-{\Xi}$ has entries $x+b$ in the first row, $a$ in the last row,
and $0$ elsewhere. Deleting the first row and the first column, we obtain an
upper triangular matrix with diagonal entries $x$ ($r-2$ times) and $x+b$.
Deleting the last row and the first column, we obtain a lower triangular
matrix whose diagonal entries are equal to $1$. Expanding the determinant
along the first column, we get
\[
\chi_{{\Xi}}(x)=(x+b)\,x^{r-2}(x+b)+a=x^{r-2}(x^{2}+b^{2})+a=f(x)+a .
\]
Since $a\notin f(\fq)$, $\chi_{{\Xi}}$ has no roots in $\fq$. Thus, ${\Xi}$ is a
solution of $\mathcal{P}({\Pi_r})$. The last claim follows from
Lemma~\ref{lem:congruence}, and such a matrix $P$ exists by
Proposition~\ref{pro:classification}(c).
\end{proof}

Collecting the above results, we obtain the solution of $\mathcal{P}(J)$ for
nonsingular matrices $J$.

\begin{cor}\label{cor:nonsingular}
Let $J\in\M_\rho(\fq)$ be a nonsingular symmetric matrix. Then,
$\mathcal{P}(J)$ has a solution if and only if $\rho\neq1$ and, in addition,
$J$ is not alternating whenever $q$ is even and $\rho=2$.
\end{cor}

\subsection{The singular case and the proof of Theorem~\ref{teo:singular}}\label{sec:singularcase}

By Lemma~\ref{lem:congruence} and Proposition~\ref{pro:classification}(a),
it suffices to solve $\mathcal{P}(J)$ for matrices of the form
$J=\diag(J_0,0_s)$, where $J_0$ is nonsingular. The next lemma describes the
solutions in terms of those of $\mathcal{P}(J_0)$.

\begin{lem}\label{lem:block}
Let $J=\diag(J_0,0_s)\in\M_r(\fq)$, where $J_0\in\M_\rho(\fq)$ is a
nonsingular symmetric matrix and $s=r-\rho$, and write
\[
X=\begin{pmatrix}X_{11}&X_{12}\\ X_{21}&X_{22}\end{pmatrix}\in\M_r(\fq),
\qquad X_{11}\in\M_\rho(\fq),\quad X_{22}\in\M_s(\fq).
\]
Then, $X$ is a solution of $\mathcal{P}(J)$ if and only if the matrix $X_{21}$
vanishes, $X_{11}$ is a solution of $\mathcal{P}(J_0)$, and $X_{22}$ has no eigenvalues
in $\fq$.
\end{lem}

\begin{proof}
We have
\[
XJ=\begin{pmatrix}X_{11}J_0 & 0\\ X_{21}J_0 & 0\end{pmatrix}
\qquad\text{and}\qquad
JX^{t}=\begin{pmatrix}J_0X_{11}^{t} & J_0X_{21}^{t}\\ 0 & 0\end{pmatrix}.
\]
Since $J_0$ is nonsingular, $XJ=JX^{t}$ if and only if $X_{21}$ vanishes
and $X_{11}J_0=J_0X_{11}^{t}$. In that case, $X$ is block upper triangular and
$\chi_X=\chi_{X_{11}}\chi_{X_{22}}$, and therefore $X$ has no eigenvalues in $\fq$ if
and only if neither $X_{11}$ nor $X_{22}$ has.
\end{proof}

\emph{We finish this section by proving Theorem~\ref{teo:singular}.}
By Proposition~\ref{pro:classification}(a), there exists $P\in\GL_r(\fq)$
such that $PJP^{t}=\diag(J_0,0_s)$, where $J_0\in\M_\rho(\fq)$ is
nonsingular and, if $q$ is even, $J_0$ is alternating if and only if $J$ is.
By Lemma~\ref{lem:congruence}, $\mathcal{P}(J)$ has a solution if and only
if $\mathcal{P}(\diag(J_0,0_s))$ has one, and, by Lemma~\ref{lem:block}, this
happens if and only if $\mathcal{P}(J_0)$ has a solution and there exists a
matrix in $\M_s(\fq)$ without eigenvalues in $\fq$. The latter condition
holds if and only if $s\neq1$: for $s=0$, the empty matrix has no
eigenvalues; for $s\geq2$, the companion matrix of a monic irreducible
polynomial of degree $s$ has no eigenvalues, as shown in the proof of
Theorem~\ref{teo:trace}; and every $1\times1$ matrix has an eigenvalue.
By Corollary~\ref{cor:nonsingular}, $\mathcal{P}(J_0)$ has a solution if and
only if conditions (a) and (c) hold. This proves the first part of the
theorem, and the second part is Lemma~\ref{lem:block}.

\begin{rem}\label{rem:explicit}
The above proofs give explicit solutions of $\mathcal{P}(J)$ whenever they
exist. Let $P\in\GL_r(\fq)$ be such that $PJP^{t}=\diag(J_0,0_s)${{.} {For}
instance, one can take as $P$ any nonsingular matrix whose last $s$ rows form
a basis of the radical $\operatorname{rad}J$ of $J$ {(defined in
Section~\ref{sec:congruence})}, because the $(i,j)$ entry of $PJP^{t}$ is
$b_J(\vv{p}_i,\vv{p}_j)$, where $\vv{p}_i$ is the $i$th row of $P$, and $b_J$
is symmetric}. Let $X_{11}$ be the
solution of $\mathcal{P}(J_0)$ given by Theorem~\ref{teo:trace} or
Theorem~\ref{teo:alternating} (the empty matrix if $\rho=0$), and let
$X_{22}$ be the companion matrix of a monic irreducible polynomial of degree
$s$ (the empty matrix if $s=0$). Then, by Lemmas~\ref{lem:congruence}
and~\ref{lem:block}, the matrix $P^{-1}\diag(X_{11},X_{22})P$ is a solution
of $\mathcal{P}(J)$. More generally, the solutions of $\mathcal{P}(J)$ are the
matrices $P^{-1}XP$, where $X$ runs over the solutions of
$\mathcal{P}(\diag(J_0,0_s))$ described in Theorem~\ref{teo:singular}.
\end{rem}

\section{Steane-like enlargements defined by a square matrix}\label{sec:construction}

In this section, we construct symplectic dual-containing codes, and hence
stabilizer codes, from two linear codes $C$ and $C_2$ of the same length and
a square matrix $A$. After recalling how stabilizer codes are obtained from
symplectic dual-containing codes, we define the codes $\Dcode(G,A;G_2)$ and
characterize when they are dual-containing (Section~\ref{sec:codesD}). Next,
we determine the matrices $A$ for which Steane's counting argument bounds the
minimum symplectic weight of these codes, which leads to codes with the shape
of a Steane enlargement (Section~\ref{sec:steane}). Finally, assuming
$C^{\perp}\subseteq C_2\subseteq C$, we characterize when suitable matrices
exist (Sections~\ref{sec:setting} to~\ref{sec:existence}).

We first fix the notation for linear codes. A linear code
$C\subseteq\fq^{n}$ of dimension $k$ and minimum (Hamming) distance $d$ is
called an $[n,k,d]_q$ code. We denote by $\wt(\vv{u})$ the Hamming weight of
$\vv{u}\in\fq^{n}$, by $\inner{\vv{u}}{\vv{v}}=\vv{u}\vv{v}^{t}$ the Euclidean
inner product of $\vv{u},\vv{v}\in\fq^{n}$, and by $C^{\perp}$ the Euclidean
dual of $C$. A \emph{generator matrix} of an $[n,k]_q$ code $C$ is a $k\times
n$ matrix of rank $k$ whose rows span $C$, and a \emph{parity-check matrix}
of $C$ is a generator matrix of $C^{\perp}$. For a code denoted $C_i$, we
write $k_i$, $d_i$, $G_i$ and $H_i$ for its dimension, its minimum distance,
a generator matrix and a parity-check matrix, respectively{.} {When} the index is
omitted, we refer to a code $C$. {If $C_i=\{\vv{0}\}$, we set
$d_i=\infty$.} For convenience, we use the same symbol for
a matrix and for the code generated by its rows.

The \emph{symplectic product} of $(\vv{a}\mid\vv{b}),(\vv{c}\mid\vv{d})\in\fq^{2n}$,
where $\vv{a},\vv{b},\vv{c},\vv{d}\in\fq^{n}$, is
\[
\sinner{(\vv{a}\mid\vv{b})}{(\vv{c}\mid\vv{d})}=\inner{\vv{a}}{\vv{d}}-\inner{\vv{b}}{\vv{c}}
=(\vv{a}\mid\vv{b})\,\Omega\,(\vv{c}\mid\vv{d})^{t},\qquad
\Omega=\begin{pmatrix}0 & I_n\\ -I_n & 0\end{pmatrix}.
\]
For a linear code $D\subseteq\fq^{2n}$, we denote by $D^{\perp_s}$ its
symplectic dual, and we say that $D$ is \emph{(symplectic) dual-containing}
if $D^{\perp_s}\subseteq D$. Since $\Omega$ is nonsingular, we have $\dim
D^{\perp_s}=2n-\dim D$ and $(D^{\perp_s})^{\perp_s}=D${.} {Hence,} $D$ is
dual-containing if and only if $D^{\perp_s}$ is self-orthogonal, that is,
$D^{\perp_s}\subseteq(D^{\perp_s})^{\perp_s}$. The \emph{symplectic weight}
of $(\vv{a}\mid\vv{b})$ is
$\wt_s(\vv{a}\mid\vv{b})=|\{i:(a_i,b_i)\neq(0,0)\}|$, and, for a subset
$S\subseteq\fq^{2n}$, $\wt_s(S)$ denotes the minimum symplectic weight of the
nonzero vectors of $S$.

As explained in the introduction, stabilizer codes
are obtained from symplectic dual-containing codes by means of the following
result.

\begin{teo}[\cite{AK,Ketkar}]\label{teo:stabilizer}
Let $D\subseteq\fq^{2n}$ be a linear code of dimension $n+\kappa$, with
$\kappa>0$, such that $D^{\perp_s}\subseteq D$. Then, there exists an
$[[n,\kappa,\delta]]_q$ stabilizer code with
$\delta=\wt_s(D\setminus D^{\perp_s})\geq\wt_s(D)$.
\end{teo}

\subsection{\texorpdfstring{The codes $\Dcode(G,A;G_2)$ and their dual-containment}{The codes D(G,A;G2) and their dual-containment}}\label{sec:codesD}

We now introduce the codes studied in this paper.

\begin{de}\label{de:codesD}
Let $C$ be an $[n,k,d]_q$ code with generator matrix
$G\in\fq^{k\times n}$, let $C_2$ be an $[n,k_2,d_2]_q$ code with generator
matrix $G_2\in\fq^{k_2\times n}$, and let $A\in\M_k(\fq)$. We denote by
$\Dcode(G,A;G_2)\subseteq\fq^{2n}$ the code generated by the rows of the
$(k+k_2)\times2n$ matrix
\[
\begin{pmatrix}G & AG\\ 0 & G_2\end{pmatrix}.
\]
\end{de}

Let us describe these codes. Since $G$ has rank $k$, the map
$\fq^{k}\to C$, $\vv{x}\mapsto\vv{x}G$, is bijective, and hence there is a
well-defined linear map $\varphi_A\colon C\to C$ given by
$\varphi_A(\vv{x}G)=\vv{x}AG$. Then,
\[
\Dcode(G,A;G_2)=\{(\vv{u}\mid\varphi_A(\vv{u})+\vv{c}):\ \vv{u}\in C,\ \vv{c}\in C_2\},
\]
and this code has dimension $k+k_2$, since
$(\vv{u}\mid\varphi_A(\vv{u})+\vv{c})=\vv{0}$ implies $\vv{u}=\vv{0}$ and
then $\vv{c}=\vv{0}$.

If $G'=PG$ with $P\in\GL_k(\fq)$ is another generator
matrix of $C$, then the rows of $(G'\mid AG')$ span the same space as those
of $(G\mid P^{-1}APG)$, and thus $\Dcode(G',A;G_2)=\Dcode(G,P^{-1}AP;G_2)$. Hence,
changing $G$ amounts to conjugating $A$.

We denote by $J=GG^{t}$ the Gram
matrix of $G$, which is a symmetric $k\times k$ matrix.

Finally, let $H_2$ be
a parity-check matrix of $C_2$. If $C^{\perp}\subseteq C_2$, then
$C_2^{\perp}\subseteq C$, and therefore every row of $H_2$ is a linear combination of
the rows of $G$, and there is a unique matrix $U\in\fq^{(n-k_2)\times k}$
such that $H_2=UG$.

Our next result characterizes the dual-containing codes $\Dcode(G,A;G_2)$.

\begin{teo}\label{teo:criterion}
With the notation of Definition~\ref{de:codesD}, the code $\Dcode(G,A;G_2)$
is dual-containing if and only if $C^{\perp}\subseteq C_2$ and
\[
U\,(AJ-JA^{t})\,U^{t}=0,
\]
where $J=GG^{t}$ {and $U$ is the matrix such that $H_2=UG$, which exists
when $C^{\perp}\subseteq C_2$}.
\end{teo}

\begin{proof}
Write $D=\Dcode(G,A;G_2)$. Since $G^{t}$ has rank $k$, there is a matrix
$G^{+}\in\fq^{k\times n}$ such that $G^{+}G^{t}=I_k$. Let
${\Gamma}=H_2G^{t}A^{t}G^{+}$, so that ${\Gamma}G^{t}=H_2G^{t}A^{t}$. We first show that
$D^{\perp_s}$ is generated by the rows of
\[
R=\begin{pmatrix}H_2 & {\Gamma}\\ 0 & H\end{pmatrix},
\]
where $H$ is a parity-check matrix of $C$. For $\vv{a},\vv{b}\in\fq^{n}$,
$\vv{x}\in\fq^{k}$ and $\vv{y}\in\fq^{k_2}$, we have
\[
\sinner{(\vv{a}\mid\vv{b})}{(\vv{x}G\mid\vv{x}AG+\vv{y}G_2)}
=(\vv{a}G^{t}A^{t}-\vv{b}G^{t})\vv{x}^{t}+\vv{a}G_2^{t}\vv{y}^{t},
\]
and hence $(\vv{a}\mid\vv{b})\in D^{\perp_s}$ if and only if
$\vv{a}G_2^{t}=\vv{0}$ and $\vv{b}G^{t}=\vv{a}G^{t}A^{t}$. The first condition
means that $\vv{a}=\boldsymbol{\alpha}H_2$ for some
$\boldsymbol{\alpha}\in\fq^{n-k_2}$, and then the second one reads
$(\vv{b}-\boldsymbol{\alpha}{\Gamma})G^{t}=\vv{0}$, that is,
$\vv{b}=\boldsymbol{\alpha}{\Gamma}+\boldsymbol{\gamma}H$ for some
$\boldsymbol{\gamma}\in\fq^{n-k}$. This proves our claim.

Hence, $D$ is dual-containing if and only if $D^{\perp_s}$ is
self-orthogonal, that is, if and only if
\[
R\Omega R^{t}=\begin{pmatrix}H_2{\Gamma}^{t}-{\Gamma}H_2^{t} & H_2H^{t}\\ -HH_2^{t} & 0\end{pmatrix}=0.
\]
Now, $H_2H^{t}=0$ means that the rows of $H$ are orthogonal to $C_2^{\perp}$,
that is, $C^{\perp}\subseteq(C_2^{\perp})^{\perp}=C_2$. In that case,
$H_2=UG$ and
\[
{\Gamma}H_2^{t}={\Gamma}G^{t}U^{t}=H_2G^{t}A^{t}U^{t}=UGG^{t}A^{t}U^{t}=U\,JA^{t}\,U^{t}.
\]
Since $J$ is symmetric, the transpose of this matrix is $UAJU^{t}$. Thus,
$H_2{\Gamma}^{t}-{\Gamma}H_2^{t}=U(AJ-JA^{t})U^{t}$, which completes the proof.
\end{proof}

If $C_2=C^{\perp}$, we may take $H_2=G$ and $U=I_k$, and hence
Theorem~\ref{teo:criterion} shows that $\Dcode(G,A;H)$, which has dimension
$n$, is symplectic self-dual if and only if $AJ$ is symmetric. In general,
the symmetry of $AJ$ is a sufficient condition, as the following consequence
of Theorem~\ref{teo:criterion} shows.

\begin{cor}\label{cor:dualcontaining}
Assume that $C^{\perp}\subseteq C_2$ and $AJ=JA^{t}$. Then,
$\Dcode(G,A;G_2)$ is a symplectic dual-containing code of dimension
$k+k_2$. Consequently, if $k+k_2>n$, there exists an $[[n,k+k_2-n]]_q$
stabilizer code.
\end{cor}

\begin{proof}
The first claim follows from Theorem~\ref{teo:criterion}, because
$AJ-JA^{t}=0$, and the second one follows from Theorem~\ref{teo:stabilizer}.
\end{proof}

Without further conditions on $A$, we only have the bound
\begin{equation}\label{eq:trivialbound}
\wt_s(\Dcode(G,A;G_2))\geq\min\{d,d_2\}.
\end{equation}
Indeed, a nonzero vector of $\Dcode(G,A;G_2)$ has the form
$(\vv{x}G\mid\vv{x}AG+\vv{c})$ with $\vv{c}\in C_2${.} {If} $\vv{x}\neq\vv{0}$, its
symplectic weight is at least $\wt(\vv{x}G)\geq d$, and if
$\vv{x}=\vv{0}$, it is the vector $(\vv{0}\mid\vv{c})$, of symplectic weight at
least $d_2$. The next subsection determines when Steane's counting argument
gives a better bound.

\subsection{Steane's counting argument}\label{sec:steane}

Throughout this subsection, we assume that $C^{\perp}\subseteq C_2$, which is
necessary for $\Dcode(G,A;G_2)$ to be dual-containing by
Theorem~\ref{teo:criterion}, but not that $C_2\subseteq C$. We use the
following data. Let $C_2'=C\cap C_2$ and $k_2'=\dim C_2'$.

We fix a
complement $C_1$ of $C_2'$ in $C$, which has dimension $k_1=k-k_2'$, and
generator matrices $G_1\in\fq^{k_1\times n}$ of $C_1$ and
$G_2'\in\fq^{k_2'\times n}$ of $C_2'$.

By the above remark on changes of
generator matrices, we may and do take
\begin{equation}\label{eq:blocks}
C=C_1\oplus C_2',\qquad
G=\begin{pmatrix}G_1\\ G_2'\end{pmatrix},\qquad
A=\begin{pmatrix}A_{11}&A_{12}\\ A_{21}&A_{22}\end{pmatrix},
\end{equation}
where we decompose every matrix $A\in\M_k(\fq)$ into four blocks, with
$A_{11}\in\M_{k_1}(\fq)$, $A_{12}\in\fq^{k_1\times k_2'}$,
$A_{21}\in\fq^{k_2'\times k_1}$ and $A_{22}\in\M_{k_2'}(\fq)$. Accordingly,
we write every $\vv{x}\in\fq^{k}$ as $\vv{x}=(\vv{x}_1\mid\vv{x}_2)$ with
$\vv{x}_1\in\fq^{k_1}$ and $\vv{x}_2\in\fq^{k_2'}$.

Finally, let
$\widehat C=C+C_2$, and let $\hat d\leq d$ be its minimum distance. Since
\[
C_1\cap C_2=C_1\cap(C\cap C_2)=C_1\cap C_2'=\{\vv{0}\},
\]
we have
$\widehat C=C_1\oplus C_2$, which has dimension $k_1+k_2$ and generator
matrix $\binom{G_1}{G_2}$.

The following codes have the shape of a Steane enlargement
(see Remark~\ref{rem:steane}).

\begin{de}\label{de:steaneshape}
Keep the above notation. For $A_1\in\M_{k_1}(\fq)$, we denote by $\St(G_1,A_1;G_2)\subseteq\fq^{2n}$
the code generated by the rows of the $(k_1+2k_2)\times2n$ matrix
\begin{equation}\label{eq:steane-shape}
\begin{pmatrix}G_1 & A_1G_1\\ G_2 & 0\\ 0 & G_2\end{pmatrix}.
\end{equation}
Since the rows of $G_1$ and $G_2$ are linearly independent, this code has
dimension $k_1+2k_2$.
\end{de}

Steane's counting argument, which we recall in the proof of
Proposition~\ref{pro:steaneshape}(ii) below, uses that, for every vector
$(\vv{u}\mid\vv{w})$ of the code with $\vv{u}\notin C_2$, the $q$ vectors
$\vv{w}-\lambda\vv{u}$, $\lambda\in\fq$, are nonzero. The next result
characterizes the matrices $A$ for which this happens. In its statement, if
$\varphi_A(C_2')\subseteq C_2'$, then $\varphi_A$ induces the linear map
$C/C_2'\to C/C_2'$, $\vv{u}+C_2'\mapsto\varphi_A(\vv{u})+C_2'$.

\begin{pro}\label{pro:steaneargument}
Let $A\in\M_k(\fq)$. Then, the following statements are equivalent.
\begin{enumerate}[label=\textup{(\roman*)}]
\item For every $(\vv{u}\mid\vv{w})\in\Dcode(G,A;G_2)$ with
$\vv{u}\notin C_2$ and every $\lambda\in\fq$, we have
$\vv{w}-\lambda\vv{u}\neq\vv{0}$.
\item $\varphi_A(C_2')\subseteq C_2'$, and the map induced by $\varphi_A$ on
$C/C_2'$ has no eigenvalues in $\fq$.
\item $A_{21}=0$, and $A_{11}$ has no eigenvalues in $\fq$.
\end{enumerate}
\end{pro}

\begin{proof}
A vector of $\Dcode(G,A;G_2)$ has the form $(\vv{u}\mid\vv{w})$ with
$\vv{u}=\vv{x}G=\vv{x}_1G_1+\vv{x}_2G_2'$ and
$\vv{w}=\vv{x}AG+\vv{y}G_2$, where $\vv{x}\in\fq^{k}$ and
$\vv{y}\in\fq^{k_2}$ are arbitrary. Since $C\cap C_2=C_2'$ and
$C=C_1\oplus C_2'$, we have $\vv{u}\in C_2$ if and only if
$\vv{x}_1=\vv{0}$. For $\lambda\in\fq$, we get
$\vv{w}-\lambda\vv{u}=\vv{x}(A-\lambda I_k)G+\vv{y}G_2$, and $\vv{y}$ can be
chosen so that this vector vanishes if and only if
$\vv{x}(A-\lambda I_k)G\in C_2$, that is, if and only if
$\vv{x}(A-\lambda I_k)G\in C_2'$, because this vector lies in $C$. Write
$\vv{x}(A-\lambda I_k)=(\vv{z}_1\mid\vv{z}_2)$ with
$\vv{z}_1\in\fq^{k_1}$ and $\vv{z}_2\in\fq^{k_2'}$, so that
$\vv{x}(A-\lambda I_k)G=\vv{z}_1G_1+\vv{z}_2G_2'$. Since
$C=C_1\oplus C_2'$ and $G_1$ has rank $k_1$, the vector
$\vv{x}(A-\lambda I_k)G$ lies in $C_2'$ if and only if $\vv{z}_1=\vv{0}$.
As $\vv{z}_1=\vv{x}S_\lambda$, we conclude that $\vv{y}$ can be chosen so
that $\vv{w}-\lambda\vv{u}=\vv{0}$ if and only if
$\vv{x}S_\lambda=\vv{0}$, where
\[
S_\lambda=\begin{pmatrix}A_{11}-\lambda I_{k_1}\\ A_{21}\end{pmatrix}\in\fq^{k\times k_1}.
\]
Hence, (i) holds if and only if, for every $\lambda\in\fq$, every vector
$\vv{x}$ of the left kernel of $S_\lambda$ satisfies $\vv{x}_1=\vv{0}$.

We first show that (iii) implies (i). If $A_{21}=0$, then
$\vv{x}S_\lambda=\vv{x}_1(A_{11}-\lambda I_{k_1})$, and this vector vanishes
only if $\vv{x}_1=\vv{0}$, because $\lambda$ is not an eigenvalue of
$A_{11}$.

Conversely, we prove that (i) implies (iii). Fix $\lambda\in\fq$. The matrix $S_\lambda$ has
$k_1+k_2'$ rows and rank at most $k_1$, and thus its left kernel has dimension at
least $k_2'$. By (i), this left kernel is contained in
$\{(\vv{0}\mid\vv{x}_2):\vv{x}_2A_{21}=\vv{0}\}$, whose dimension is
$k_2'-\rk A_{21}$. Hence, $A_{21}=0$, and then
$\vv{x}_1(A_{11}-\lambda I_{k_1})=\vv{0}$ implies $\vv{x}_1=\vv{0}$, that is,
$\lambda$ is not an eigenvalue of $A_{11}$.

Finally, we show that (ii) and (iii) are equivalent. The $j$th row of the second block row of $AG$
is $(A_{21})_jG_1+(A_{22})_jG_2'$, where $(A_{21})_j$ and $(A_{22})_j$ are
the $j$th rows of $A_{21}$ and $A_{22}$. It lies in $C_2'$ if and only if
$(A_{21})_jG_1\in C_1\cap C_2'=\{\vv{0}\}$, that is, if and only if
$(A_{21})_j=\vv{0}$. Hence, $\varphi_A(C_2')\subseteq C_2'$ if and only if
$A_{21}=0$. In that case, the classes of the rows of $G_1$ form a basis of
$C/C_2'$, and the matrix of the map induced by $\varphi_A$ in this basis is
$A_{11}$, because the rows of $A_{12}G_2'$ lie in $C_2'$.
\end{proof}

\begin{de}\label{de:steaneapplies}
We say that \emph{Steane's argument applies to} a matrix $A\in\M_k(\fq)$ if
the equivalent conditions of Proposition~\ref{pro:steaneargument} hold, that
is, if $A_{21}=0$ and $A_{11}$ has no eigenvalues in $\fq$.
\end{de}

Our next result describes the codes $\Dcode(G,A;G_2)$ with $A_{21}=0$, and it
gives the distance bound obtained by Steane's argument. Recall that $\hat d$
denotes the minimum distance of $\widehat C=C+C_2=C_1\oplus C_2$.

\begin{pro}\label{pro:steaneshape}
Let $A\in\M_k(\fq)$ with $A_{21}=0$. Then, the following statements hold.
\begin{enumerate}[label=\textup{(\roman*)}]
\item The code $\Dcode(G,A;G_2)$ is generated by the rows of
\begin{equation}\label{eq:nonsteane}
\begin{pmatrix}G_1 & A_{11}G_1\\ G_2' & 0\\ 0 & G_2\end{pmatrix},
\end{equation}
and hence it does not depend on $A_{12}$ and $A_{22}$. Moreover,
\[
\Dcode(G,A;G_2)=\St(G_1,A_{11};G_2)\cap(C\times\fq^{n}),
\]
and the inclusion
$\Dcode(G,A;G_2)\subseteq\St(G_1,A_{11};G_2)$ is an equality if and only if
$C_2\subseteq C$.
\item If $A_{11}$ has no eigenvalues in $\fq$, then
\[
\wt_s(\Dcode(G,A;G_2))\geq\min\Bigl\{d_2,\ \hat d+\Bigl\lceil\tfrac{d}{q}\Bigr\rceil\Bigr\}
\geq\min\Bigl\{d_2,\Bigl\lceil\tfrac{q+1}{q}\,\hat d\Bigr\rceil\Bigr\}.
\]
\end{enumerate}
\end{pro}

\begin{proof}
Write $D=\Dcode(G,A;G_2)$ and $\widehat D=\St(G_1,A_{11};G_2)$.

We start with (i). As $A_{21}=0$, the rows of $(G\mid AG)$ are those of
$(G_1\mid A_{11}G_1+A_{12}G_2')$ and $(G_2'\mid A_{22}G_2')$. Since the rows
of $G_2'$ lie in $C_2$, the blocks $A_{12}G_2'$ and $A_{22}G_2'$ can be
removed by subtracting linear combinations of the rows of $(0\mid G_2)$,
which gives \eqref{eq:nonsteane}. The inclusion $D\subseteq\widehat D\cap(C\times\fq^{n})$
holds because $C_2'\subseteq C_2$ and the first components of the vectors of
$D$ lie in $C$. Conversely, let
$(\vv{a}G_1+\vv{b}G_2\mid\vv{a}A_{11}G_1+\vv{c}G_2)\in\widehat D$ with
$\vv{a}G_1+\vv{b}G_2\in C$. Then, $\vv{b}G_2\in C\cap C_2=C_2'$, and therefore
$\vv{b}G_2=\vv{b}'G_2'$ for some $\vv{b}'\in\fq^{k_2'}$, and the vector lies
in $D$ by \eqref{eq:nonsteane}. Finally, $D$ has dimension
$k+k_2=k_1+k_2'+k_2$, and $\widehat D$ has dimension $k_1+2k_2$. They
coincide if and only if $k_2'=k_2$, that is, if and only if $C_2\subseteq C$.

We now prove (ii). By (i), a nonzero vector of $D$ has the form
$\vv{v}=(\vv{u}\mid\vv{w})$ with $\vv{u}=\vv{x}G_1+\vv{y}G_2'$ and
$\vv{w}=\vv{x}A_{11}G_1+\vv{z}G_2$. If $\vv{x}=\vv{0}$, then
$\vv{u}\in C_2'\subseteq C_2$ and $\vv{w}\in C_2$ are not both zero, and
$\wt_s(\vv{v})\geq d_2$. Otherwise, $\vv{u}$ is a nonzero vector of $C$, and hence
$\wt(\vv{u})\geq d$, whereas, for every $\lambda\in\fq$, the vector
\[
\vv{w}-\lambda\vv{u}=\vv{x}(A_{11}-\lambda I_{k_1})G_1+(\vv{z}G_2-\lambda\vv{y}G_2')
\]
is a nonzero vector of $\widehat C=C_1\oplus C_2$, because
$\vv{x}(A_{11}-\lambda I_{k_1})\neq\vv{0}${.} {Hence,}
$\wt(\vv{w}-\lambda\vv{u})\geq\hat d$. Now, fix a coordinate $i$ with
$(u_i,w_i)\neq(0,0)$. If $u_i=0$, then $\vv{u}$ vanishes at $i$ and none of
the $q$ vectors $\vv{w}-\lambda\vv{u}$ does. If $u_i\neq0$, then exactly one
of the vectors $\vv{w}-\lambda\vv{u}$ vanishes at $i$, namely the one with
$\lambda=w_i/u_i$. In both cases, exactly $q$ of the $q+1$ vectors $\vv{u}$
and $\vv{w}-\lambda\vv{u}$, $\lambda\in\fq$, are nonzero at $i$, while all of
them vanish at the coordinates $i$ with $(u_i,w_i)=(0,0)$. Therefore,
\[
q\,\wt_s(\vv{v})=\wt(\vv{u})+\sum_{\lambda\in\fq}\wt(\vv{w}-\lambda\vv{u})\geq d+q\hat d,
\]
that is, $\wt_s(\vv{v})\geq\hat d+\lceil d/q\rceil$. The last inequality of
the statement follows from $d\geq\hat d$.
\end{proof}

If $C_2\not\subseteq C$, the generator matrix \eqref{eq:nonsteane} of
$\Dcode(G,A;G_2)$ given by Proposition~\ref{pro:steaneshape}(i) does not
have the shape of \eqref{eq:steane-shape}, because its second block row is
formed by a generator matrix of $C_2'=C\cap C_2$, and not of $C_2$.

When $C_2\subseteq C$, Proposition~\ref{pro:steaneshape} gives Steane's
bound. Indeed, in this case $C_2'=C_2$, $\widehat C=C$ and $\hat d=d$, and thus
$\Dcode(G,A;G_2)=\St(G_1,A_{11};G_2)$ for every $A$ with $A_{21}=0$, and,
since $d+\lceil d/q\rceil=\lceil\frac{q+1}{q}d\rceil$, we obtain
\begin{equation}\label{eq:steane-bound}
\wt_s(\St(G_1,A_1;G_2))\geq\min\Bigl\{d_2,\Bigl\lceil\tfrac{q+1}{q}\,d\Bigr\rceil\Bigr\}
\end{equation}
for every $A_1\in\M_{k_1}(\fq)$ without eigenvalues in $\fq$.

Conversely,
if $C_2\subseteq C$, the vectors of $\Dcode(G,A;G_2)$ whose first component
is $\vv{x}_2G_2$, with $\vv{x}_2\in\fq^{k_2}$, are the vectors
$(\vv{x}_2G_2\mid\vv{x}_2A_{21}G_1+\vv{x}_2A_{22}G_2+\vv{c})$ with
$\vv{c}\in C_2$, because $G$ has rank $k$. Hence,
$(\vv{x}_2G_2\mid\vv{0})\in\Dcode(G,A;G_2)$ if and only if
$\vv{x}_2A_{21}G_1\in C_1\cap C_2=\{\vv{0}\}$, that is, if and only if
$\vv{x}_2A_{21}=\vv{0}$. Thus, $\Dcode(G,A;G_2)$ contains the rows of
$(G_2\mid0)$, as the shape \eqref{eq:steane-shape} requires, if and only if
$A_{21}=0$.

\begin{rem}[Steane's enlargement]\label{rem:steane}
The bound \eqref{eq:steane-bound} is the bound of Steane's enlargement of
CSS codes, which we now recall in our notation. Steane
\cite[Theorem~1]{Steane-enl} considered binary codes $C_2\subseteq C$ such
that $C_2^{\perp}\subseteq C_2$ and $k\geq k_2+2$. In his construction, the
generator matrix of the symplectic code has the shape
\eqref{eq:steane-shape}, where $A_1$ is nonsingular and has no fixed points,
that is, $A_1$ has no eigenvalues in $\mathbb{F}_2$, and it gives a
stabilizer code with parameters $[[n,k+k_2-n]]_2$ {that is pure to
$\min\{d_2,\lceil3d/2\rceil\}$}{. In particular, its minimum distance is at
least this number}. Hamada
\cite[Section~XIV-B]{Hamada} extended this construction to an arbitrary
finite field $\fq$. With the same assumptions $C_2^{\perp}\subseteq
C_2\subseteq C$ and $k\geq k_2+2$, and with a nonsingular matrix $A_1$ such
that $\vv{x}A_1\neq\lambda\vv{x}$ for all nonzero $\vv{x}\in\fq^{k_1}$ and
all $\lambda\in\fq$, that is, without eigenvalues in $\fq$
\cite[Appendix~I-A]{Hamada}, he obtained a stabilizer code with parameters
$[[n,k+k_2-n,\geq\min\{d_2^{*},\lceil\frac{q+1}{q}d^{*}\rceil\}]]_q$, where
$d_2^{*}=\wt(C_2\setminus C^{\perp})\geq d_2$ and
$d^{*}=\wt(C\setminus C^{\perp})\geq d$ \cite[Lemma~5 and
Corollary~4]{Hamada}{.} {As} he points out, Steane's bound uses $d_2$ and $d$
instead. Hamada also notes that such matrices exist as soon as $k_1\geq2$:
for instance, the companion matrix of a polynomial of degree $k_1$ without
roots in $\fq$ \cite[Lemmas~7 and~8]{Hamada}. Ling, Luo and Xing
\cite[Theorem~2.6]{Chao} also generalized Steane's construction to an
arbitrary finite field $\fq$. Under the assumptions $C_2^{\perp}\subseteq
C_2\subseteq C$ and $k\geq k_2+2$, they take the generator matrix
\eqref{eq:steane-shape} with a nonsingular matrix $A_1$ without eigenvalues
in $\fq$, which exists by \cite[Lemma~2.5]{Chao}, and they obtain a
stabilizer code with parameters $[[n,k+k_2-n]]_q$ {that is pure to
$\min\{d_2,\lceil\frac{q+1}{q}d\rceil\}$}, which is the bound
\eqref{eq:steane-bound}.

In these three constructions, $C_2$ contains its dual, and then every matrix $A_1$
gives a dual-containing code (see Remark~\ref{rem:steanecase} below). Our
approach differs in two respects. First, the bound of
Proposition~\ref{pro:steaneshape}(ii) is a statement on minimum symplectic
weights that requires neither $C_2^{\perp}\subseteq C_2$ nor
dual-containment. Second, in the rest of this section, we replace the
assumption $C_2^{\perp}\subseteq C_2$ by the weaker assumption
$C^{\perp}\subseteq C_2$, and we determine exactly which matrices $A_1$ give
dual-containing codes. Finally, the identity
$q\,\wt_s(\vv{u}\mid\vv{w})=\wt(\vv{u})+\sum_{\lambda\in\fq}\wt(\vv{w}-\lambda\vv{u})$
used in the proof of Proposition~\ref{pro:steaneshape}(ii) is
\cite[Lemma~2.4]{Chao}, written in a slightly different form{.} {For} $q=2$, it
is the identity
$2\wt_s(\vv{u}\mid\vv{w})=\wt(\vv{u})+\wt(\vv{w})+\wt(\vv{u}+\vv{w})$ used
by Steane, whereas Hamada used an averaging argument over $\lambda\in\fq$.
\end{rem}

\subsection{\texorpdfstring{The setting $C^{\perp}\subseteq C_2\subseteq C$}{The setting C perp in C2 in C}}\label{sec:setting}

From now on, we assume that
\begin{equation}\label{eq:hyp}
C^{\perp}\subseteq C_2\subseteq C.
\end{equation}
Proposition~\ref{pro:withoutC2} and Remark~\ref{rem:whyhyp} at the end of this section explain that dropping
the inclusion $C_2\subseteq C$ only yields subcodes of the codes obtained
under \eqref{eq:hyp}. Under \eqref{eq:hyp}, we have $C_2'=C_2$, $k_2'=k_2$,
$\widehat C=C$ and $\hat d=d$, and the data \eqref{eq:blocks} become
\[
C=C_1\oplus C_2,\qquad k_1=k-k_2,\qquad G=\begin{pmatrix}G_1\\ G_2\end{pmatrix}.
\]
By Propositions~\ref{pro:steaneargument} and~\ref{pro:steaneshape}, the codes
$\Dcode(G,A;G_2)$ for which Steane's argument applies are exactly the codes
$\St(G_1,A_1;G_2)$ with $A_1\in\M_{k_1}(\fq)$ without eigenvalues in $\fq$,
and they satisfy the bound \eqref{eq:steane-bound}. We also write
\[
J_1=G_1G_1^{t},\qquad J_{12}=G_1G_2^{t},\qquad J_2=G_2G_2^{t},\qquad
J=GG^{t}=\begin{pmatrix}J_1 & J_{12}\\ J_{12}^{t} & J_2\end{pmatrix}.
\]
Notice that \eqref{eq:hyp} implies $C^{\perp}\subseteq C$, and therefore $C\times C$ is
symplectic dual-containing and, if $2k>n$, Theorem~\ref{teo:stabilizer} gives
the CSS code $[[n,2k-n,\geq d]]_q$ of $C$. The code $\St(G_1,A_1;G_2)$ is
contained in $C\times C${. The} stabilizer codes that it gives have
dimension $k+k_2-n$, which is smaller than $2k-n$ when $k_1>0$. However, the
bound \eqref{eq:steane-bound} exceeds $d$ whenever $d_2>d$.

\medskip
The aim of the rest of this section is to answer the following \nb{two
questions. For} which matrices $A_1\in\M_{k_1}(\fq)$ without eigenvalues in $\fq$ is
$\St(G_1,A_1;G_2)$ dual-containing, and when do such matrices exist?

We proceed in four steps. In Section~\ref{sec:adapted}, we construct a
parity-check matrix of $C_2$ adapted to $G_1$, which defines a symmetric
$k_1\times k_1$ matrix $J_F$. In Section~\ref{sec:exact}, we show that
$\St(G_1,A_1;G_2)$ is dual-containing if and only if $J_FA_1$ is symmetric,
so that the matrices we look for are the transposes of the solutions of
$\mathcal{P}(J_F)$. \nb{Section~\ref{sec:invariants} expresses} in terms of
the codes the rank and the nullity of $J_F$ (the \emph{nullity} of a matrix
$M\in\M_r(\fq)$ is $r-\rk M$, that is, the dimension of its left kernel)
and, for $q$ even, whether $J_F$ is alternating, which, by Theorem~\ref{teo:singular}, decide whether
$\mathcal{P}(J_F)$ has a solution. Finally, \nb{Section~\ref{sec:existence}
combines} these results with Theorem~\ref{teo:singular} and \nb{obtains} the
stabilizer codes.

\subsection{\texorpdfstring{A parity-check matrix of $C_2$ adapted to $G_1$}{A parity-check matrix of C2 adapted to G1}}\label{sec:adapted}

To decide whether $\St(G_1,A_1;G_2)$ is dual-containing, we need its
symplectic dual, which involves a parity-check matrix of $C_2$. Recall that
$H$ denotes a parity-check matrix of $C$, of size $(n-k)\times n$. Our next
lemma provides a parity-check matrix of $C_2$ whose product with $G_1^{t}$
is as simple as possible, and it introduces the symmetric matrix $J_F$ that
governs our construction.

\begin{lem}\label{lem:adaptedH2}
Assume \eqref{eq:hyp}. Then, there exists a matrix $F\in\fq^{k_1\times n}$
whose rows lie in $C_2^{\perp}$ and such that $FG_1^{t}=I_{k_1}$. Moreover,
for every such matrix $F$, the matrix $H_2=\binom{H}{F}$ satisfies the
following statements, where $J_F=FF^{t}\in\M_{k_1}(\fq)$.
\begin{enumerate}[label=\textup{(\roman*)}]
\item $H_2G_1^{t}=\binom{0}{I_{k_1}}$.
\item $H_2$ is a parity-check matrix of $C_2$.
\item $H_2H_2^{t}=\diag(0_{n-k},J_F)$.
\item The matrix $J_F$ does not depend on the choice of $F$.
\end{enumerate}
\end{lem}

\begin{proof}
We first prove the existence of $F$. Consider the linear map
$C_2^{\perp}\to\fq^{k_1}$, $\vv{z}\mapsto\vv{z}G_1^{t}$. We have
$\vv{z}G_1^{t}=\vv{0}$ if and only if $\vv{z}\in C_1^{\perp}$, and thus its kernel
is $C_2^{\perp}\cap C_1^{\perp}=(C_1+C_2)^{\perp}=C^{\perp}$, of dimension
$n-k$. Hence, its image has dimension $(n-k_2)-(n-k)=k_1$, and the map is
surjective. Taking as $i$th row of $F$ a preimage of the $i$th vector of the
canonical basis of $\fq^{k_1}$, we obtain $FG_1^{t}=I_{k_1}$.

Now, let $F$ be any such matrix. We begin with (i). The rows of $H$ lie in $C^{\perp}$
and those of $G_1$ lie in $C$, and therefore $HG_1^{t}=0$ and
\[
H_2G_1^{t}=\begin{pmatrix}HG_1^{t}\\ FG_1^{t}\end{pmatrix}=\begin{pmatrix}0\\ I_{k_1}\end{pmatrix}.
\]

Next, we prove (ii). We first check that the rows of $H_2$ lie in $C_2^{\perp}$. Those
of $F$ do by the choice of $F$, and those of $H$ lie in $C^{\perp}$, which is
contained in $C_2^{\perp}$ because $C_2\subseteq C$. Next, the rows of $H_2$
are linearly independent\nb{. Indeed,} if $\vv{a}H+\vv{b}F=\vv{0}$, then multiplying on the
right by $G_1^{t}$ and using (i) gives $\vv{b}=\vv{0}${.} {Hence,}
$\vv{a}H=\vv{0}$, and $\vv{a}=\vv{0}$ because $H$ has full rank. Since \nb{$H_2$
has} $(n-k)+k_1=n-k_2=\dim C_2^{\perp}$ \nb{rows}, they form a basis of
$C_2^{\perp}$, that is, $H_2$ is a parity-check matrix of $C_2$.

We now show (iii). We have
\[
H_2H_2^{t}=\begin{pmatrix}HH^{t} & HF^{t}\\ FH^{t} & FF^{t}\end{pmatrix}.
\]
The rows of $H$ and $F$ lie in $C$, because $C^{\perp}\subseteq C$ and
$C_2^{\perp}\subseteq C$ by \eqref{eq:hyp}, and those of $H$ lie in
$C^{\perp}$. Thus, $HH^{t}=0$ and $HF^{t}=0$, which proves (iii).

Finally, we prove (iv). Let $F'$ be another matrix as in the statement. The rows of $F'-F$
lie in $C_2^{\perp}$ and satisfy $(F'-F)G_1^{t}=0$, and hence they lie in
$C_2^{\perp}\cap C_1^{\perp}=C^{\perp}$, and $F'=F+WH$ for some matrix $W$.
Since $HF^{t}=0$ and $HH^{t}=0$, we get $F'F'^{t}=FF^{t}$, which proves (iv).
\end{proof}

\begin{rem}\label{rem:computeF}
In practice, $F$ can be computed from any parity-check matrix $H_2^{0}$ of
$C_2$. Indeed, $H_2^{0}=PH_2$ for some nonsingular matrix $P$, and, by
Lemma~\ref{lem:adaptedH2}(i), $H_2^{0}G_1^{t}$ has rank $k_1$, and there is a
matrix $N\in\fq^{k_1\times(n-k_2)}$ with $NH_2^{0}G_1^{t}=I_{k_1}${.} {Then,} we
may take $F=NH_2^{0}$. The matrix $J_F$ also behaves well under a change of
generator matrices. Let $\widetilde G_1=PG_1+WG_2$ and $\widetilde G_2=P_2G_2$,
with $P\in\GL_{k_1}(\fq)$, $W\in\fq^{k_1\times k_2}$ and $P_2\in\GL_{k_2}(\fq)$.
Then, $P^{-t}F$ satisfies the conditions of Lemma~\ref{lem:adaptedH2} for
$\widetilde G_1$, and thus $J_F$ is replaced by the congruent matrix
$P^{-t}J_FP^{-1}$. Moreover, subtracting suitable linear combinations of the
rows of $(G_2\mid0)$ and $(0\mid G_2)$, one sees that
$\St(\widetilde G_1,PA_1P^{-1};\widetilde G_2)=\St(G_1,A_1;G_2)$. Thus, the
choice of the generator matrices only changes $A_1$ by conjugation and $J_F$
by congruence.
\end{rem}

\begin{rem}\label{rem:JFJ1}
The matrix $J_F$ should not be confused with the Gram matrix $J_1$ of $G_1$.
The rows of $F$ lie in $C_2^{\perp}\subseteq C$, and therefore $F=P_1G_1+P_2G_2$ for
some matrices $P_1$ and $P_2$. Since $FG_1^{t}=I_{k_1}$ and $FG_2^{t}=0$, we
get $J_F=FF^{t}=P_1^{t}$ and $P_1J_1+P_2J_{12}^{t}=I_{k_1}$. In particular,
if $C_1$ and $C_2$ are orthogonal, that is, if $J_{12}=0$, then $J_1$ is
nonsingular and $J_F=J_1^{-1}$. In general, however, the rank of $J_1$
depends on the choice of the complement $C_1$, unlike that of $J_F$\nb{.
Replacing} $G_1$ by $G_1+WG_2$ changes neither $F$ nor $J_F$, but it replaces
$J_1$ by $J_1+WJ_{12}^{t}+J_{12}W^{t}+WJ_2W^{t}$.
\end{rem}

\subsection{\texorpdfstring{Dual-containment of $\St(G_1,A_1;G_2)$}{Dual-containment of St(G1,A1;G2)}}\label{sec:exact}

With the parity-check matrix $H_2$ of Lemma~\ref{lem:adaptedH2}, the
symplectic dual of $\St(G_1,A_1;G_2)$ has a simple generator matrix, and the
dual-containment of this code becomes a condition on $k_1\times k_1$
matrices.

\begin{pro}\label{pro:exact-adapted}
Assume \eqref{eq:hyp}, let $F$\nb{, $J_F$ and $H$} be as in Lemma~\ref{lem:adaptedH2},
and let $A_1\in\M_{k_1}(\fq)$. Then, the following statements hold.
\begin{enumerate}[label=\textup{(\roman*)}]
\item The symplectic dual of $\St(G_1,A_1;G_2)$ is generated by the rows of
\[
R=\begin{pmatrix}H & 0\\ F & A_1^{t}F\\ 0 & H\end{pmatrix}.
\]
\item $\St(G_1,A_1;G_2)$ is dual-containing if and only if $J_FA_1$ is
symmetric, that is, if and only if $A_1^{t}J_F=J_FA_1$.
\end{enumerate}
\end{pro}

\begin{proof}
First, we prove (i). A vector $(\vv{a}\mid\vv{b})$ is orthogonal to the rows of $(0\mid G_2)$
if and only if $\vv{a}\in C_2^{\perp}$, and to the rows of $(G_2\mid0)$ if
and only if $\vv{b}\in C_2^{\perp}$. By Lemma~\ref{lem:adaptedH2}(ii), we may
write $\vv{a}=\boldsymbol{\alpha}H+\vv{x}F$ and
$\vv{b}=\boldsymbol{\beta}H+\vv{y}F$, and Lemma~\ref{lem:adaptedH2}(i) gives
$\vv{a}G_1^{t}=\vv{x}$ and $\vv{b}G_1^{t}=\vv{y}$. Hence, orthogonality to
the rows of $(G_1\mid A_1G_1)$, which reads
$\vv{a}(A_1G_1)^{t}-\vv{b}G_1^{t}=\vv{0}$, becomes $\vv{y}=\vv{x}A_1^{t}$.
Therefore, the symplectic dual consists of the vectors
$\boldsymbol{\alpha}(H\mid0)+\vv{x}(F\mid A_1^{t}F)+\boldsymbol{\beta}(0\mid H)$.

Next, we show (ii). The code $\St(G_1,A_1;G_2)$ is dual-containing if and only if its
symplectic dual is self-orthogonal, that is, if and only if $R\Omega
R^{t}=0$. Computing by blocks and using $HH^{t}=0$ and $HF^{t}=0$, which
follow from Lemma~\ref{lem:adaptedH2}(iii), we get
\[
R\Omega R^{t}=\begin{pmatrix}H\\ F\\ 0\end{pmatrix}\begin{pmatrix}0\\ A_1^{t}F\\ H\end{pmatrix}^{t}
-\begin{pmatrix}0\\ A_1^{t}F\\ H\end{pmatrix}\begin{pmatrix}H\\ F\\ 0\end{pmatrix}^{t}
=\begin{pmatrix}0&0&0\\ 0&J_FA_1-A_1^{t}J_F&0\\ 0&0&0\end{pmatrix},
\]
and (ii) follows.
\end{proof}

The condition of Proposition~\ref{pro:exact-adapted} only involves
$k_1\times k_1$ matrices, whereas the sufficient condition of
Corollary~\ref{cor:dualcontaining} involves the $k\times k$ matrix $J$. Both
conditions give the same matrices $A_1$ when the blocks $A_{12}$ and $A_{22}$
are free (\nb{see the forthcoming} Proposition~\ref{pro:withoutC2}){.}

\subsection{\texorpdfstring{The rank, the nullity and the alternating character of $J_F$}{The rank, the nullity and the alternating character of JF}}\label{sec:invariants}

By Proposition~\ref{pro:exact-adapted}(ii), a matrix $A_1$ without
eigenvalues in $\fq$ makes $\St(G_1,A_1;G_2)$ dual-containing if and only if
$X=A_1^{t}$ is a solution of $\mathcal{P}(J_F)$, because $\chi_X=\chi_{A_1}$.
By Theorem~\ref{teo:singular}, whether $\mathcal{P}(J_F)$ has a solution
depends only on the rank $\rho=\rk J_F$, on the nullity $s=k_1-\rho$ of
$J_F$ and, when $q$ is even, on whether $J_F$ is alternating. These data do
not depend on the choice of $F$ by Lemma~\ref{lem:adaptedH2}(iv)\nb{. Our}
next lemma expresses them in terms of the codes. We denote by $\mathbf{1}$
the all-one vector of $\fq^{n}$.

\begin{lem}\label{lem:JF}
Assume \eqref{eq:hyp}, let $F$ be as in Lemma~\ref{lem:adaptedH2}, and let
$\rho=\rk J_F$ and $s=k_1-\rho$. Then, the following statements hold.
\begin{enumerate}[label=\textup{(\roman*)}]
\item $\rho=\dim(C_2+C_2^{\perp})-k_2$, and $\rk(H_2'H_2'^{t})=\rho$ for every
parity-check matrix $H_2'$ of $C_2$. Moreover,
$s=\dim(C_2\cap C_2^{\perp})-(n-k)\geq0$.
\item If $q$ is even, then $J_F$ is alternating if and only if
$\mathbf{1}\in C_2$.
\end{enumerate}
\end{lem}

\begin{proof}
We begin with (i). The map $\boldsymbol{\beta}\mapsto\boldsymbol{\beta}H_2'$ is a bijection
from $\fq^{n-k_2}$ onto $C_2^{\perp}$, and
$\boldsymbol{\beta}H_2'H_2'^{t}=\vv{0}$ if and only if
$\boldsymbol{\beta}H_2'\in(C_2^{\perp})^{\perp}=C_2$. Hence, the left kernel
of $H_2'H_2'^{t}$ is isomorphic to $C_2\cap C_2^{\perp}$, and
\[
\rk(H_2'H_2'^{t})=(n-k_2)-\dim(C_2\cap C_2^{\perp})=\dim(C_2+C_2^{\perp})-k_2,
\]
because $\dim(C_2+C_2^{\perp})=n-\dim(C_2\cap C_2^{\perp})$. For the matrix
$H_2$ of Lemma~\ref{lem:adaptedH2}, we have $H_2H_2^{t}=\diag(0_{n-k},J_F)$,
and hence this number is $\rk J_F=\rho$. Moreover,
\[
s=k_1-(n-k_2)+\dim(C_2\cap C_2^{\perp})=\dim(C_2\cap C_2^{\perp})-(n-k),
\]
and $s\geq0$ because $C^{\perp}\subseteq C_2\cap C_2^{\perp}$.

Finally, we prove (ii). By \eqref{eq:alternating}, $J_F$ is alternating if and only if
$\vv{x}J_F\vv{x}^{t}=\inner{\vv{x}F}{\vv{x}F}=0$ for every
$\vv{x}\in\fq^{k_1}$. By Lemma~\ref{lem:adaptedH2}(ii), every
$\vv{z}\in C_2^{\perp}$ can be written as $\vv{z}=\vv{y}H+\vv{x}F$, and
$\inner{\vv{z}}{\vv{z}}=\inner{\vv{x}F}{\vv{x}F}$, because the rows of $H$
are orthogonal to $C\supseteq C_2^{\perp}$. Thus, $J_F$ is alternating if and
only if $\inner{\vv{z}}{\vv{z}}=0$ for every $\vv{z}\in C_2^{\perp}$. In
characteristic two, we have
$\inner{\vv{z}}{\vv{z}}=\sum_iz_i^{2}=(\sum_iz_i)^{2}=\inner{\vv{z}}{\mathbf{1}}^{2}$,
and thus this condition is equivalent to
$\mathbf{1}\in(C_2^{\perp})^{\perp}=C_2$.
\end{proof}

\begin{rem}\label{rem:EA}
The formula $\rk(H_2'H_2'^{t})=n-k_2-\dim(C_2\cap C_2^{\perp})$ of
Lemma~\ref{lem:JF}(i) is well known: it gives the number of maximally
entangled pairs needed by the entanglement-assisted quantum code obtained
from $C_2$ \cite{GJG,Wilde}.
\end{rem}

\subsection{\texorpdfstring{Existence of suitable matrices $A_1$ and the resulting stabilizer codes}{Existence of suitable matrices A1 and the resulting stabilizer codes}}\label{sec:existence}

We can now state the main result of this section. It characterizes the
existence of matrices $A_1$ for which Steane's argument applies and
$\St(G_1,A_1;G_2)$ is dual-containing, describes all of them, and gives the
parameters of the resulting stabilizer codes. It requires no hypothesis
beyond \eqref{eq:hyp}.

\begin{teo}\label{teo:existence}
Assume \eqref{eq:hyp}, and let $\rho$ and $s$ be as in Lemma~\ref{lem:JF}.
Then, there exists $A_1\in\M_{k_1}(\fq)$ without eigenvalues in $\fq$ such
that $\St(G_1,A_1;G_2)$ is dual-containing if and only if the following three
conditions hold:
\begin{enumerate}[label=\textup{(\alph*)}]
\item $\rho\neq1$;
\item $s\neq1$;
\item if $q$ is even and $\rho=2$, then $\mathbf{1}\notin C_2$.
\end{enumerate}
Moreover, if $F$ is as in Lemma~\ref{lem:adaptedH2}, these matrices are
exactly the matrices $A_1=X^{t}$ such that $X$ is a solution of
$\mathcal{P}(J_F)$. If, in addition, $J_F=\diag(J_0,0_s)$ with $J_0$
nonsingular, they are the matrices
\[
A_1=\begin{pmatrix}Y_{11}&0\\ Y_{21}&Y_{22}\end{pmatrix},
\qquad Y_{11}\in\M_{\rho}(\fq),\quad Y_{21}\in\fq^{s\times\rho},\quad
Y_{22}\in\M_{s}(\fq),
\]
such that $J_0Y_{11}$ is symmetric and $Y_{11}$ and $Y_{22}$ have no
eigenvalues in $\fq$.

Finally, if $k+k_2>n$, then, for each such matrix
$A_1$, $\St(G_1,A_1;G_2)$ gives a stabilizer code with parameters
\[
\Bigl[\Bigl[\,n,\;k+k_2-n,\;\geq\min\Bigl\{d_2,\Bigl\lceil\tfrac{q+1}{q}\,d\Bigr\rceil\Bigr\}\Bigr]\Bigr]_q .
\]
\end{teo}

\begin{proof}
By Proposition~\ref{pro:exact-adapted}(ii), $\St(G_1,A_1;G_2)$ is
dual-containing if and only if $X=A_1^{t}$ satisfies $XJ_F=J_FX^{t}$. Since
$\chi_X=\chi_{A_1}$, the matrix $X$ has no eigenvalues in $\fq$ if and only
if $A_1$ has none. Hence, the matrices $A_1$ of the statement are exactly the
transposes of the solutions of \nb{the problem} $\mathcal{P}(J_F)$ \nb{stated in
Section~\ref{sec:single}}. The matrix $J_F$ is
symmetric of size $k_1$ and rank $\rho$, and, by Lemma~\ref{lem:JF}(ii), if
$q$ is even, then $J_F$ is alternating if and only if $\mathbf{1}\in C_2$.
Therefore, Theorem~\ref{teo:singular} shows that $\mathcal{P}(J_F)$ has a
solution if and only if (a), (b) and (c) hold.

If $J_F=\diag(J_0,0_s)$,
Theorem~\ref{teo:singular} also shows that the solutions of
$\mathcal{P}(J_F)$ are the matrices
$X=\left(\begin{smallmatrix}X_{11}&X_{12}\\ 0&X_{22}\end{smallmatrix}\right)$
with $X_{11}J_0=J_0X_{11}^{t}$ and $X_{11}$ and $X_{22}$ without eigenvalues
in $\fq$, and the description of the matrices $A_1$ follows by taking
$Y_{11}=X_{11}^{t}$, $Y_{21}=X_{12}^{t}$ and $Y_{22}=X_{22}^{t}${.} {Notice} that
$X_{11}J_0=J_0X_{11}^{t}$ means that $J_0Y_{11}=(J_0Y_{11})^{t}$.

The last claim follows from Theorem~\ref{teo:stabilizer} and the bound
\eqref{eq:steane-bound}, because $\St(G_1,A_1;G_2)$ has dimension
$k_1+2k_2=k+k_2$.
\end{proof}

\begin{rem}\label{rem:steanecase}
In the setting of Steane's enlargement (Remark~\ref{rem:steane}),
$C_2^{\perp}\subseteq C_2=(C_2^{\perp})^{\perp}$, and therefore the rows of $F$, which
lie in $C_2^{\perp}$, are pairwise orthogonal and $J_F=0$. Then, every matrix
$A_1$ makes $\St(G_1,A_1;G_2)$ dual-containing, and the conditions of
Theorem~\ref{teo:existence} reduce to $k_1\neq1$. At the other extreme, if
$\rho=1$, then every matrix $A_1$ for which $\St(G_1,A_1;G_2)$ is
dual-containing has an eigenvalue in $\fq$.
\end{rem}

{The next remark compares our construction with a related construction of
entanglement-assisted quantum error-correcting codes.

\begin{rem}\label{rem:GHM}
The code $\St(G_1,A_1;G_2)$ relates to the Steane enlargement of entanglement-assisted
quantum error-correcting codes introduced in \cite{GHM-EA}. Assume that
$k_1\geq2$. By Proposition~\ref{pro:exact-adapted}(i), the symplectic dual of
$\St(G_1,A_1;G_2)$ is the code $D_A$ of \cite[Definition~5]{GHM-EA} defined
by the decomposition $C_2^{\perp}=\langle H\rangle\oplus\langle F\rangle$
(that is, \nb{with the notation of \cite{GHM-EA},} $B_r=H$ and $B_t=F$) and by the matrix $A=A_1^{t}$. Since
$FF^{t}=J_F$, $HH^{t}=0$ and $HF^{t}=0$, the number of maximally entangled
pairs given by \cite[Theorem~6]{GHM-EA} for this code is
$c'=\frac12\rk(J_FA_1-A_1^{t}J_F)$. Hence, $\St(G_1,A_1;G_2)$ is
dual-containing if and only if $c'=0$, and the lower bound on the minimum
distance given in \cite[Theorem~6]{GHM-EA} coincides with
\eqref{eq:steane-bound}. Moreover, since $\langle H\rangle$ and
$\langle F\rangle$ are orthogonal, \cite[Theorem~10]{GHM-EA} applies and
shows that $c'=0$ for the block diagonal matrices $A$ considered there when a
certain square block $A_0$ is symmetric. However, $A$ is chosen in
\cite{GHM-EA} so that the rank of $A_0-A_0^{t}$, and hence $c'$, is as large
as possible. Our results go beyond \cite{GHM-EA} in several respects.
Proposition~\ref{pro:exact-adapted} describes all the matrices $A_1$ with
$c'=0$, which need not be block diagonal. Theorem~\ref{teo:existence} gives an
exact criterion for the existence of such matrices without eigenvalues in
$\fq$, which relies on the complete solution of $\mathcal{P}(J)$ in
Section~\ref{sec:single}. Our construction is formulated in terms of the
inclusions $C^{\perp}\subseteq C_2\subseteq C$, and, in
Section~\ref{sec:jaffine}, it gives new binary codes.
\end{rem}
}

We finish this section by explaining why we may restrict ourselves to the
inclusions \eqref{eq:hyp}. To this end, we keep only the inclusion
$C^{\perp}\subseteq C_2$, with the notation of Section~\ref{sec:steane}. The
next proposition shows that, for the matrices $A$ with $A_{21}=0$, and in
particular for those to which Steane's argument applies, the dual-containment
of $\Dcode(G,A;G_2)$ only depends on the block $A_{11}$, and that it is
decided by the codes $(\widehat C,C_1,C_2)$, which satisfy \eqref{eq:hyp}. It
also shows that, for these matrices, the sufficient condition of
Corollary~\ref{cor:dualcontaining} is also necessary, provided that the
blocks $A_{12}$ and $A_{22}$ are free. \nb{Recall that $k_1=\dim C_1$ and
$k=\dim C$.}

\begin{pro}\label{pro:withoutC2}
Assume that $C^{\perp}\subseteq C_2$, and keep the notation of
Section~\ref{sec:steane}. Then, the codes $(\widehat C,C_1,C_2)$ satisfy
\eqref{eq:hyp}, that is,
$\widehat C^{\perp}\subseteq C_2\subseteq\widehat C$, and
$\St(G_1,A_1;G_2)$ is the code of Definition~\ref{de:steaneshape} built from
them for every $A_1\in\M_{k_1}(\fq)$. Moreover, let $A\in\M_k(\fq)$ with
$A_{21}=0$, let $J=GG^{t}$, and let $J_F$ be the matrix of
Lemma~\ref{lem:adaptedH2} for $(\widehat C,C_1,C_2)$. Then, the following
statements are equivalent:
\begin{enumerate}[label=\textup{(\alph*)}]
\item $\Dcode(G,A;G_2)$ is dual-containing;
\item $\St(G_1,A_{11};G_2)$ is dual-containing;
\item $A_{11}^{t}J_F=J_FA_{11}$;
\item there is $A'\in\M_k(\fq)$ with $A'_{21}=0$ and $A'_{11}=A_{11}$ such
that $A'J$ is symmetric.
\end{enumerate}
\end{pro}

\begin{proof}
We begin with the first claim. Since $C\subseteq\widehat C$, we have
$\widehat C^{\perp}\subseteq C^{\perp}\subseteq C_2\subseteq\widehat C$.
Moreover, $\widehat C=C_1\oplus C_2$, with generator matrix
$\binom{G_1}{G_2}$, and $\widehat C\cap C_2=C_2${.} {Thus,} the data
\eqref{eq:blocks} for $(\widehat C,C_1,C_2)$ are $G_1$ and $G_2$, and
Definition~\ref{de:steaneshape} gives the code $\St(G_1,A_1;G_2)$.

Next, we prove the equivalences. Write $D=\Dcode(G,A;G_2)$ and
$\widehat D=\St(G_1,A_{11};G_2)$. First, we show that (a) implies (b). Since
$D\subseteq\widehat D$ by Proposition~\ref{pro:steaneshape}(i), statement (a)
gives $\widehat D^{\perp_s}\subseteq D^{\perp_s}\subseteq D\subseteq\widehat D$,
that is, (b).

Statements (b) and (c) are equivalent by
Proposition~\ref{pro:exact-adapted}(ii), applied to $(\widehat C,C_1,C_2)$.

We now prove that (c) implies (d). Let $F$ be as in
Lemma~\ref{lem:adaptedH2} for $(\widehat C,C_1,C_2)$. Its rows lie in
$C_2^{\perp}\subseteq C$, and hence $F={\Phi}G$ for some ${\Phi}\in\fq^{k_1\times k}$.
Let ${\Theta}=\binom{I_{k_1}}{0}\in\fq^{k\times k_1}$. Since $FG_1^{t}=I_{k_1}$ and
$FG_2'^{t}=0$, we get ${\Phi}J=FG^{t}={\Theta}^{t}$, and therefore
$J_F=FF^{t}={\Phi}(FG^{t})^{t}={\Phi}{\Theta}$. Assuming (c), let
\[
A'={\Theta}A_{11}{\Theta}^{t}+J{\Theta}A_{11}^{t}{\Phi}-J{\Theta}J_FA_{11}{\Theta}^{t}.
\]
Using ${\Theta}^{t}{\Theta}=I_{k_1}$ and ${\Phi}{\Theta}=J_F$, we get
$A'{\Theta}={\Theta}A_{11}+J{\Theta}(A_{11}^{t}J_F-J_FA_{11})={\Theta}A_{11}$, that is, $A'_{21}=0$ and
$A'_{11}=A_{11}$. Moreover, ${\Phi}J={\Theta}^{t}$ gives
$A'J={\Theta}A_{11}{\Theta}^{t}J+J{\Theta}A_{11}^{t}{\Theta}^{t}-J{\Theta}J_FA_{11}{\Theta}^{t}J$, which is symmetric,
because the first two terms are the transpose of each other and $J_FA_{11}$
is symmetric.

Finally, we show that (d) implies (a). If (d) holds, then
$\Dcode(G,A';G_2)$ is dual-containing by Corollary~\ref{cor:dualcontaining},
and it equals $D$ by Proposition~\ref{pro:steaneshape}(i), because
$A'_{21}=0$ and $A'_{11}=A_{11}$.
\end{proof}

Thus, for the matrices $A$ to which Steane's argument applies,
dual-containment depends only on $A_{11}$, and Theorem~\ref{teo:existence},
applied to $(\widehat C,C_1,C_2)$, decides whether such matrices exist.
\nb{Our next remark explains why we assume \eqref{eq:hyp}.}

\begin{rem}\label{rem:whyhyp}
Assume that $C^{\perp}\subseteq C_2$ but $C_2\not\subseteq C$, and let
$A\in\M_k(\fq)$ be a matrix to which Steane's argument applies such that
$\Dcode(G,A;G_2)$ is dual-containing. By Proposition~\ref{pro:withoutC2}, the
code $\St(G_1,A_{11};G_2)$ is dual-containing as well, and we can compare the
stabilizer codes given by these two codes.

First, we compare their dimensions. By Proposition~\ref{pro:steaneshape}(i),
$\Dcode(G,A;G_2)$ is a proper subcode of $\St(G_1,A_{11};G_2)$: their
dimensions are $k_1+k_2'+k_2$ and $k_1+2k_2$, and $k_2'<k_2$. Hence, the
stabilizer code given by $\St(G_1,A_{11};G_2)$ has larger dimension, by
$k_2-k_2'$.

Second, we compare the lower bounds on their minimum distances. By
Proposition~\ref{pro:steaneshape}(ii),
$\wt_s(\Dcode(G,A;G_2))\geq\min\{d_2,\hat d+\lceil d/q\rceil\}$, whereas the
bound \eqref{eq:steane-bound}, applied to $(\widehat C,C_1,C_2)$, gives
$\wt_s(\St(G_1,A_{11};G_2))\geq\min\{d_2,\hat d+\lceil\hat d/q\rceil\}$. Thus,
the first bound exceeds the second one by at most
$\lceil d/q\rceil-\lceil\hat d/q\rceil$, and it does not exceed it at all when
the second bound already equals $d_2$, as happens for all the codes of
Section~\ref{sec:jaffine}.

Therefore, dropping the inclusion $C_2\subseteq C$ loses $k_2-k_2'$
dimensions in exchange for a possible small gain in the lower bound on the
minimum distance, and this is why we assume \eqref{eq:hyp}. Finally, for the
matrices to which Steane's argument does not apply,
Theorem~\ref{teo:criterion} still decides dual-containment, but we only have
the bound \eqref{eq:trivialbound}.
\end{rem}

\section{Binary quantum codes from cyclotomic cosets}\label{sec:jaffine}

In this last section, we apply the construction of
Section~\ref{sec:construction} to binary cyclic codes, namely, to binary
subfield-subcodes of univariate $\cJ$-affine variety codes \cite{QINP}. Since
all our examples are binary, we only present the theory in this case. In
Section~\ref{sec:cyclic}, we recall these codes and their basic properties.
In Section~\ref{sec:choice}, we choose the codes $C$, $C_1$ and $C_2$ of
Section~\ref{sec:construction} among them, and we express in terms of
cyclotomic cosets all the data required by Theorem~\ref{teo:existence}: the
inclusions \eqref{eq:hyp}, the dimensions, the rank $\rho$ and the nullity
$s$ of $J_F$, and bounds on the minimum distances $d$ and $d_2$. In
Section~\ref{sec:A1distance}, we explain how the matrix $A_1$ is constructed
and how the exact minimum distance of the resulting codes is determined.
Section~\ref{sec:example} carries out the whole construction step by step for
the code $[[127,90,8]]_2$. Finally, Section~\ref{sec:newcodes} presents the
new codes, and Section~\ref{sec:comparison} compares them with other
constructions.

\subsection{Binary cyclic codes from cyclotomic cosets}\label{sec:cyclic}

Let $m\geq2$, let $n=2^{m}-1$, and let $\xi$ be a primitive element of
$\mathbb{F}_{2^m}$. We identify the set of exponents $\{0,1,\dots,n-1\}$ with
$\mathbb{Z}_n=\mathbb{Z}/n\mathbb{Z}$. The \emph{cyclotomic coset} of
$a\in\mathbb{Z}_n$ is $\I_a=\{a,2a,4a,\dots\}$, we write $i_a=|\I_a|$, and we denote by $\mathcal{A}$ the set of minimal
representatives of the cyclotomic cosets. The coset
$\I_{-a}=\{-b:b\in\I_a\}$ is the \emph{opposite} of $\I_a$, and $\I_a$ is
\emph{self-opposite} if $\I_{-a}=\I_a$. Since ${b\mapsto-b}$ maps
$\I_a$ bijectively onto $\I_{-a}$, we have $i_{-a}=i_a$. For a union
$\Delta$ of cyclotomic cosets, we write $-\Delta=\{-b:b\in\Delta\}$, which is
again a union of cyclotomic cosets.

We now recall the codes of \cite{QINP} and \cite{galindo-hernando}
that we use, in the particular case of one variable. Let
${\mathcal{R}}=\mathbb{F}_{2^m}[{Z}]/\langle {Z}^{n}-1\rangle$, and consider the evaluation map
\[
\ev\colon {\mathcal{R}}\to\mathbb{F}_{2^m}^{n},\qquad
\ev(f)=\bigl(f(1),f(\xi),\dots,f(\xi^{n-1})\bigr),
\]
which is well defined because $1,\xi,\dots,\xi^{n-1}$ are the roots of
${Z}^{n}-1$, and which is an isomorphism of $\mathbb{F}_{2^m}$-vector spaces
\cite[Proposition~2]{galindo-hernando}. For a union $\Delta$ of cyclotomic
cosets, let $C_\Delta\subseteq\mathbb{F}_{2^m}^{n}$ be the code spanned by the
vectors $\ev({Z}^{b})$, $b\in\Delta$, and let
\[
E_\Delta=C_\Delta\cap\mathbb{F}_2^{n}
\]
be its subfield-subcode over $\mathbb{F}_2$. With the notation of
\cite{QINP}, $C_\Delta$ is the $\cJ$-affine variety code $E^{\cJ}_\Delta$ in
one variable, with $\cJ=\{1\}$ and $N_1=2^{m}$, whose evaluation points are
the $n$th roots of unity, and $E_\Delta$ is its subfield-subcode
$E^{\cJ,\sigma}_\Delta$ over $\mathbb{F}_2$. Since $\Delta$ is a union of cyclotomic cosets,
$E_\Delta$ is a binary cyclic code. For $a\in\mathbb{Z}_n$, we write
$\Es{a}=E_{\I_a}$.

The codes $\Es{a}$ have the following basis. For $a\in\mathcal{A}$, let
$\beta_a=\xi^{n/(2^{i_a}-1)}$, which is a primitive element of the subfield
$\mathbb{F}_{2^{i_a}}$ of $\mathbb{F}_{2^m}$, and let
$T_a(f)=f+f^{2}+\cdots+f^{2^{i_a-1}}$ for $f\in{\mathcal{R}}$. By
\cite[Theorem~4]{QINP} and \cite[Theorems~3 and~4]{galindo-hernando}, the
vectors
\[
\ev\bigl(T_a(\beta_a^{l}{Z}^{a})\bigr),\qquad 0\leq l\leq i_a-1,
\]
form a basis of $\Es{a}$ over $\mathbb{F}_2$, which we call the
\emph{standard basis} of $\Es{a}$, and
$E_\Delta=\bigoplus_{a\in\mathcal{A},\ \I_a\subseteq\Delta}\Es{a}$. In
particular, $\Es{0}$ is spanned by the all-one vector $\mathbf{1}$. When
$i_a=m$, we have $\beta_a=\xi$ and $T_a=\Ttr$, where
$\Ttr(f)=f+f^{2}+\cdots+f^{2^{m-1}}${.} {We} use the calligraphic letter
$\Ttr$ to distinguish this map from the trace $\Tr$ of
Section~\ref{sec:nonsingular}. Then, the standard basis of $\Es{a}$
consists of the vectors $\ev(\Ttr(\xi^{l}{Z}^{a}))$, $0\leq l\leq m-1$, whose
$i$th coordinates are the absolute traces $\Ttr(\xi^{l}\xi^{a(i-1)})$ of the
elements $\xi^{l}\xi^{a(i-1)}\in\mathbb{F}_{2^m}$.

The following proposition states four known facts that will be useful.
Part (i) can be found in
\cite{Bier,galindo-hernando,QINP}. In the language of cyclic codes,
the codes $\Es{a}$ are the minimal cyclic codes of length $n$, that is, the
nonzero binary cyclic codes of length $n$ that contain no other nonzero cyclic
code, and (i) is the decomposition of $\mathbb{F}_2^{n}$ into minimal cyclic
codes \cite[Chapter~8]{MS77}. Part (ii) follows from
\cite[Proposition~1]{QINP}, because $\inner{\ev({Z}^{a})}{\ev({Z}^{b})}\neq0$ if
and only if $a+b\equiv0\pmod{n}$, together with (i). Part (iii) follows from
(i) and (ii) by counting dimensions, and it agrees with
\cite[Theorem~5]{galindo-hernando}, with
\cite[Proposition~2 and Theorem~5(3)]{QINP} and with Delsarte's theorem
\cite{Delsarte75}. Part (iv) is the BCH bound \cite{Pless}, since the zeros
of the cyclic code $E_\Delta$ include $\xi^{-{b}}$ for ${b}\notin\Delta$.

\begin{pro}\label{pro:jfacts}
Let $\Delta$ be a union of cyclotomic cosets. Then, the following statements
hold.
\begin{enumerate}[label=\textup{(\roman*)}]
\item $\dim\Es{a}=i_a$ for every $a\in\mathcal{A}$, and
$\mathbb{F}_2^{n}=\bigoplus_{a\in\mathcal{A}}\Es{a}$.
\item If $\I_b\neq\I_{-a}$, then $\Es{a}$ and $\Es{b}$ are orthogonal.
Moreover, the Euclidean product induces a nondegenerate pairing
$\Es{a}\times\Es{-a}\to\mathbb{F}_2$.
\item $E_\Delta^{\perp}=\bigoplus_{b\in\mathcal{A},\ \I_b\not\subseteq\Delta}\Es{-b}$.
\item If $\mathbb{Z}_n\setminus\Delta$ contains $\nu$ cyclically consecutive
integers, then $d(E_\Delta)\geq\nu+1$.
\end{enumerate}
\end{pro}

By Proposition~\ref{pro:jfacts}(i), every $\vv{v}\in\mathbb{F}_2^{n}$ can be
written uniquely as $\vv{v}=\sum_{a\in\mathcal{A}}\vv{v}_a$ with
$\vv{v}_a\in\Es{a}${.} {We} call $\vv{v}_a$ the \emph{component} of $\vv{v}$ in
$\Es{a}$. All the codes considered below have the form
${V}=\bigoplus_{a\in\mathcal{A}}{V}_a$ with ${V}_a\subseteq\Es{a}$. For two such
codes ${V}$ and ${V'}$, a vector lies in ${V\cap V'}$ if and only if each of its
components lies in ${V_a\cap V'_a}$, that is,
${V\cap V'}=\bigoplus_{a\in\mathcal{A}}({V_a\cap V'_a})$. In particular, $\Es{b}$ is
contained in ${V}$ if and only if ${V}_b=\Es{b}$.

\subsection{Choice of the codes and their parameters}\label{sec:choice}

We now choose the codes $C$, $C_1$ and $C_2$ of
Section~\ref{sec:construction}. Throughout the rest of this section,
$\Delta_0$, $\Delta_1$ and $\Delta_2$ are pairwise disjoint unions of
cyclotomic cosets such that $\Delta_0\cup\Delta_1\cup\Delta_2=\mathbb{Z}_n$,
and we take
\[
C=E_{\Delta_1\cup\Delta_2}.
\]
Thus, $\Delta_0$ is the set of exponents that do not occur in $C$. The
simplest choice of $C_1$ and $C_2$ is $C_1=E_{\Delta_1}$ and
$C_2=E_{\Delta_2}$. As we \nb{will} see, it is sometimes necessary to move part
of a code $\Es{-a}$ with $\I_{-a}\subseteq\Delta_2$ from $C_2$ to $C_1$.
More precisely, let $\I_a\subseteq\Delta_1$ be a coset that is not
self-opposite and such that $\I_{-a}\subseteq\Delta_2$, let
$0\leq\ell\leq i_a$, and write $\Es{-a}=L\oplus L'$, where $L$ is spanned by
the first $\ell$ vectors of the standard basis of $\Es{-a}$, that is, of
$\Es{b}$, where $b\in\mathcal{A}$ is the minimal representative of
$\I_{-a}$, and $L'$ by the
remaining ones. We take
\begin{equation}\label{eq:split}
C_1=E_{\Delta_1}\oplus L\qquad\text{and}\qquad C_2=L'\oplus E_{\Delta_2\setminus\I_{-a}},
\end{equation}
and we say that we \emph{split} the coset $\I_{-a}$ with $\ell$ vectors. If
$\ell=0$, then $C_1=E_{\Delta_1}$ and $C_2=E_{\Delta_2}$, and we say that
there is no splitting{.} {In} that case, the coset $\I_a$ plays no role. In all
cases, $C=C_1\oplus C_2$.

The next lemma gives all the data required by Theorem~\ref{teo:existence} in
terms of $\Delta_0$, $\Delta_1$, $\Delta_2$ and $\ell$. Recall from
Section~\ref{sec:construction} that $k$, $k_1$ and $k_2$ are the dimensions
of $C$, $C_1$ and $C_2$, that $d$ and $d_2$ are the minimum distances of $C$
and $C_2$, and that, under \eqref{eq:hyp}, $\rho$ and $s=k_1-\rho$ are the
rank and the nullity of the matrix $J_F$ of Lemma~\ref{lem:adaptedH2}.

\begin{lem}\label{lem:choice}
With the above notation, the following statements hold.
\begin{enumerate}[label=\textup{(\roman*)}]
\item $k=n-|\Delta_0|$, $k_1=|\Delta_1|+\ell$ and $k_2=|\Delta_2|-\ell$.
\item The codes satisfy $C^{\perp}\subseteq C_2\subseteq C$ if and only if
$-\Delta_0\subseteq\Delta_2$.
\item If $-\Delta_0\subseteq\Delta_2$, then
$\rho=|\Delta_1\cap(-\Delta_1)|+2\ell$ and $s=|\Delta_1|-|\Delta_1\cap(-\Delta_1)|-\ell$.
\item If $\I_0\subseteq\Delta_1$, then $\mathbf{1}\notin C_2${.} {Hence,} if, in
addition, $-\Delta_0\subseteq\Delta_2$, then $J_F$ is not alternating.
\item If $\Delta_0$ contains $\nu_0$ cyclically consecutive integers, then
$d\geq\nu_0+1$. If $\Delta_0\cup\Delta_1$ contains $\nu$ cyclically consecutive
integers, then $d_2\geq\nu+1$.
\end{enumerate}
\end{lem}

\begin{proof}
If $\ell=0$, then $C_1=E_{\Delta_1}$ and $C_2=E_{\Delta_2}$, and the
arguments below remain valid after deleting all the references to $\I_a$,
$L$ and $L'${.} {In} particular, $\dim(C_2\cap C_2^{\perp})$ \nb{equals the value $\tau$
introduced below} in the proof of (iii).

We first prove (i). By Proposition~\ref{pro:jfacts}(i),
$\dim E_\Delta=|\Delta|$ for every union $\Delta$ of cyclotomic cosets, and
the standard basis of $\Es{-a}$ has $i_{-a}=i_a$ vectors, because
$\dim\Es{-a}=i_{-a}$ and ${b\mapsto-b}$ maps $\I_a$ bijectively onto
$\I_{-a}$, so that $\dim L=\ell$ and
$\dim L'=i_a-\ell$. Hence, $k=|\Delta_1|+|\Delta_2|=n-|\Delta_0|$,
$k_1=|\Delta_1|+\ell$ and $k_2=(i_a-\ell)+|\Delta_2|-i_a=|\Delta_2|-\ell$.

Next, we show (ii). Since $C_2\subseteq E_{\Delta_2}\subseteq C$, we only
have to study the inclusion $C^{\perp}\subseteq C_2$. By
Proposition~\ref{pro:jfacts}(iii),
$C^{\perp}=\bigoplus_{\I_b\subseteq\Delta_0}\Es{-b}$. The component of $C_2$
in $\Es{c}$ is $\Es{c}$ if $\I_c\subseteq\Delta_2$ and $\I_c\neq\I_{-a}$, it is
$L'$ if $\I_c=\I_{-a}$, and it is $\{\vv{0}\}$ otherwise. If
$\I_b\subseteq\Delta_0$, then $\I_{-b}\neq\I_{-a}$, because
$\I_a\subseteq\Delta_1$. Therefore, $\Es{-b}\subseteq C_2$ if and only if
$\I_{-b}\subseteq\Delta_2$, and $C^{\perp}\subseteq C_2$ if and only if
$-\Delta_0\subseteq\Delta_2$.

We now prove (iii). By (ii), the codes satisfy \eqref{eq:hyp}, and, by
Lemma~\ref{lem:JF}(i),
\[
\rho=\dim(C_2+C_2^{\perp})-k_2=n-k_2-\dim(C_2\cap C_2^{\perp}).
\]
We compute $C_2^{\perp}$. By Proposition~\ref{pro:jfacts}(ii), a vector
$\vv{v}$ is orthogonal to $\Es{c}$ if and only if its component $\vv{v}_{-c}$
is orthogonal to $\Es{c}$, that is, if and only if $\vv{v}_{-c}=\vv{0}$,
because the pairing $\Es{-c}\times\Es{c}\to\mathbb{F}_2$ is nondegenerate.
Similarly, $\vv{v}$ is orthogonal to $L'\subseteq\Es{-a}$ if and only if
$\vv{v}_a$ is orthogonal to $L'$. Hence, the component of $C_2^{\perp}$ in
$\Es{c}$ is $\Es{c}$ if $\I_{-c}\not\subseteq\Delta_2$, it is
$\{\vv{u}\in\Es{a}:\vv{u}\perp L'\}$ if $\I_c=\I_a$, and it is $\{\vv{0}\}$
otherwise. Comparing with the components of $C_2$ given in the proof of (ii),
and using that $\I_a\subseteq\Delta_1$ and that $\I_a\neq\I_{-a}$, we obtain
that the component of $C_2\cap C_2^{\perp}$ in $\Es{c}$ is $\Es{c}$ if
$\I_c\subseteq\Delta_2$, $\I_c\neq\I_{-a}$ and $\I_{-c}\not\subseteq\Delta_2$;
it is $L'$ if $\I_c=\I_{-a}$, because $\I_a\not\subseteq\Delta_2$; and it is
$\{\vv{0}\}$ otherwise.

Let ${\tau}=|\{{b}\in\Delta_2:-{b}\notin\Delta_2\}|$. Since
$\I_{-a}\subseteq\Delta_2$ and $\I_a\not\subseteq\Delta_2$, the coset
$\I_{-a}$ contributes $i_a$ to ${\tau}$, and we get
$\dim(C_2\cap C_2^{\perp})={\tau}-i_a+(i_a-\ell)={\tau}-\ell$. By (i), it follows that
\[
\rho=n-|\Delta_2|+\ell-({\tau}-\ell)=|\{{b}\in\mathbb{Z}_n:{b}\notin\Delta_2\}|-{\tau}+2\ell .
\]
The map ${b\mapsto-b}$ is a bijection from $\{{b}\in\Delta_2:-{b}\notin\Delta_2\}$
onto $\{{c}\notin\Delta_2:-{c}\in\Delta_2\}$. Therefore,
\[
|\{{b}\in\mathbb{Z}_n:{b}\notin\Delta_2\}|-{\tau}=|\{{c}\in\mathbb{Z}_n:{c}\notin\Delta_2,\ -{c}\notin\Delta_2\}|.
\]
Finally, we show that the latter set is $\Delta_1\cap(-\Delta_1)$. If ${c}$ and
$-{c}$ do not belong to $\Delta_2$, then ${c}\notin\Delta_0$, because
$-\Delta_0\subseteq\Delta_2$, and thus ${c}\in\Delta_1${.} {In} the same way,
$-{c}\in\Delta_1$. The converse is clear. This proves the formula for $\rho$,
and the formula for $s=k_1-\rho$ follows from (i).

To prove (iv), notice that $\mathbf{1}$ spans $\Es{0}$, and that the component
of $C_2$ in $\Es{0}$ is $\{\vv{0}\}$ when $\I_0\subseteq\Delta_1$. Thus,
$\mathbf{1}\notin C_2$, and Lemma~\ref{lem:JF}(ii) shows that $J_F$ is not
alternating.

Finally, (v) follows from Proposition~\ref{pro:jfacts}(iv), because
$C=E_{\Delta_1\cup\Delta_2}$, the complement of $\Delta_1\cup\Delta_2$ is
$\Delta_0$, and $C_2\subseteq E_{\Delta_2}$, whose complement is
$\Delta_0\cup\Delta_1$.
\end{proof}

Combining Lemma~\ref{lem:choice} with Theorem~\ref{teo:existence}, we obtain
the following result, which gives all our codes.

\begin{teo}\label{teo:cyclicconstruction}
With the above notation, assume that $-\Delta_0\subseteq\Delta_2$ and
$\I_0\subseteq\Delta_1$, let $\rho_0=|\Delta_1\cap(-\Delta_1)|$, and let
$\nu_0$ and $\nu$ be as in Lemma~\ref{lem:choice}(v). If
\[
\rho_0+2\ell\neq1,\qquad |\Delta_1|-\rho_0-\ell\neq1\qquad\text{and}\qquad
\kappa=n-2|\Delta_0|-|\Delta_1|-\ell>0,
\]
then there exist matrices $A_1\in\M_{k_1}(\mathbb{F}_2)$ without eigenvalues
in $\mathbb{F}_2$ such that $\St(G_1,A_1;G_2)$ is dual-containing, and each
of them gives a stabilizer code with parameters
\[
\Bigl[\Bigl[\,n,\;\kappa,\;\geq\min\Bigl\{\nu+1,\Bigl\lceil\tfrac{3}{2}(\nu_0+1)\Bigr\rceil\Bigr\}\Bigr]\Bigr]_2 .
\]
\end{teo}

\begin{proof}
By Lemma~\ref{lem:choice}(ii), the codes satisfy \eqref{eq:hyp}. By
Lemma~\ref{lem:choice}(iii), the first two conditions mean that $\rho\neq1$
and $s\neq1$, and condition (c) of Theorem~\ref{teo:existence} holds by
Lemma~\ref{lem:choice}(iv). Moreover, by Lemma~\ref{lem:choice}(i),
$k+k_2-n=(n-|\Delta_0|)+(n-|\Delta_0|-|\Delta_1|-\ell)-n=\kappa$, where we use
that $|\Delta_2|=n-|\Delta_0|-|\Delta_1|$. Hence, Theorem~\ref{teo:existence}
gives the matrices $A_1$ and a stabilizer code with parameters
$[[n,\kappa,\geq\min\{d_2,\lceil\frac{3}{2}d\rceil\}]]_2$, and the bound
follows from Lemma~\ref{lem:choice}(v).
\end{proof}

Theorem~\ref{teo:cyclicconstruction} shows how to choose the sets. The set
$\Delta_0$ should contain a run of consecutive integers, which bounds $d$,
and $\Delta_0\cup\Delta_1$ a longer one, which bounds $d_2$. To obtain a
large dimension $\kappa$, the sets $\Delta_0$ and $\Delta_1$ and the number
$\ell$ should be as small as possible. Then, $\Delta_2$ is the complement of
$\Delta_0\cup\Delta_1$, and the condition $-\Delta_0\subseteq\Delta_2$ means
that neither $\Delta_0$ nor $\Delta_1$ meets $-\Delta_0$. The condition
$\I_0\subseteq\Delta_1$ is natural: if the run for $d_2$ contains $0$, then
$\I_0\not\subseteq\Delta_2$, and $\I_0\subseteq\Delta_0$ is impossible,
because $-\I_0=\I_0$ would have to be contained in $\Delta_2$ (see
Section~\ref{sec:comparison} for the advantage that this gives over Steane's
enlargement).

The only obstruction that appears in our examples is $\rho=1$. If
$\ell=0$ and $\Delta_1$ contains $\I_0$ but no other coset whose opposite is
also contained in $\Delta_1$, then $\rho=\rho_0=1$, and
Theorem~\ref{teo:existence} shows that every matrix $A_1$ that makes
$\St(G_1,A_1;G_2)$ dual-containing has an eigenvalue in $\mathbb{F}_2$. For
$n=127$, this always happens when $\Delta_1$ contains no pair of opposite
cosets, because $\I_0$ is the only self-opposite coset: if $\I_{-b}=\I_b$
with $b\neq0$, then $127$ divides $b(2^{j}+1)$ for some $0\leq j\leq6$, which
is impossible because $127$ is prime and $2^{j}+1\leq65$. Splitting with
$\ell=1$ solves this problem at the cost of one dimension, since it gives
$\rho=\rho_0+2$. For $n=255$, the coset $\I_{85}=\{85,170\}$ is
self-opposite, and including it in $\Delta_1$ gives $\rho_0=3$ without
splitting.

\subsection{The matrix \texorpdfstring{$A_1$}{A1} and the exact minimum distance}\label{sec:A1distance}

For each code, we construct a solution $X$ of $\mathcal{P}(J_F)$ as in
Remark~\ref{rem:explicit}, and we set $A_1=X^{t}$, as in
Theorem~\ref{teo:existence}. More precisely, we choose $P$ with
$PJ_FP^{t}=\diag(J_0,0_s)$, as in {Remark~\ref{rem:explicit}}{.} {By} Lemma~\ref{lem:choice}(iv), the
matrix $J_0$ is not alternating. Then, we let $X_0$ be the solution of
$\mathcal{P}(J_0)$ given by the proof of Theorem~\ref{teo:trace} for the
smallest irreducible polynomial of degree $\rho$ over $\mathbb{F}_2$, we let
$X_R$ be the companion matrix of the smallest irreducible polynomial of degree
$s$, and we define $X=P^{-1}\diag(X_0,X_R)P$. Here, polynomials over $\mathbb{F}_2$ are ordered by reading their
coefficients as the binary digits of an integer\nb{, that is, the polynomial
$a_0+a_1x+\cdots+a_dx^{d}$ corresponds to the integer
$a_0+2a_1+\cdots+2^{d}a_d$. For instance, $x^{3}+x+1$ and $x^{3}+x^{2}+1$
correspond to $11$ and $13$, and the former is the smaller one}{.} {The} parameters of the codes
do not depend on these choices.

For our codes, the minimum distance of the resulting stabilizer codes does
not depend on the choice of $A_1$, and it can be determined exactly by means
of the next result. Recall from the introduction that, in terms of a dual-containing
code $D$, the stabilizer code given by $D$ is pure if $D^{\perp_s}$ contains
no nonzero vector of symplectic weight smaller than its minimum distance.

\begin{pro}\label{pro:exactdistance}
Assume \Hyp, and let $A_1\in\M_{k_1}(\fq)$ be a matrix such that the code
$\St(G_1,A_1;G_2)$ of Definition~\ref{de:steaneshape} is symplectic
dual-containing and has dimension $n+\kappa$, with $\kappa>0$. Let $\delta_0$ be a positive integer such
that $\wt_s(\St(G_1,A_1;G_2))\geq\delta_0$. If there exists $\vv{y}\in C_2$
with $\vv{y}G_1^{t}\neq\vv{0}$ and $\wt(\vv{y})=\delta_0$, then the
stabilizer code given by $\St(G_1,A_1;G_2)$ is a pure $[[n,\kappa,\delta_0]]_q$
code.
\end{pro}

\begin{proof}
Write $D=\St(G_1,A_1;G_2)$. The vector $(\vv{0}\mid\vv{y})$ lies in $D$, and
its symplectic products with the rows of $(G_1\mid A_1G_1)$ are the entries
of $-\vv{y}G_1^{t}\neq\vv{0}${.} {Hence,} $(\vv{0}\mid\vv{y})\notin D^{\perp_s}$.
By Theorem~\ref{teo:stabilizer}, the minimum distance $\delta$ of the
stabilizer code satisfies
\[
\delta_0\leq\wt_s(D)\leq\wt_s(D\setminus D^{\perp_s})=\delta\leq\wt(\vv{y})=\delta_0,
\]
and thus $\delta=\delta_0$. Finally, $D^{\perp_s}\subseteq D$, and therefore
every nonzero vector of $D^{\perp_s}$ has symplectic weight at least
$\wt_s(D)\geq\delta$, that is, the code is pure.
\end{proof}

The condition on $\vv{y}$ does not involve $A_1$. Therefore, if it holds,
every matrix $A_1$ given by Theorem~\ref{teo:cyclicconstruction} gives a pure
code with the same parameters.

\subsection{\texorpdfstring{A worked example: the code $[[127,90,8]]_2$}{A worked example: the code [[127,90,8]]}}\label{sec:example}

We now carry out the whole construction for the code $[[127,90,8]]_2$.

Let $m=7$, so that $n=127$, and let
$\mathbb{F}_{128}=\mathbb{F}_2[t]/(t^7+t+1)$, with $\xi$ the class of $t$.
There are $19$ cyclotomic cosets, namely $\I_0=\{0\}$ and $18$ cosets of
cardinality $7$, whose minimal representatives are $1$, $3$, $5$, $7$, $9$,
$11$, $13$, $15$, $19$, $21$, $23$, $27$, $29$, $31$, $43$, $47$, $55$ and
$63$.

We take
\[
\Delta_0=\I_1\cup\I_3,\qquad \Delta_1=\I_0\cup\I_5,
\]
and we let $\Delta_2$ be the union of the remaining $15$ cosets, where
\[
\I_1=\{1,2,4,8,16,32,64\},\quad \I_3=\{3,6,12,24,48,65,96\},\quad
\I_5=\{5,10,20,33,40,66,80\}.
\]
The opposites of $\I_1$ and $\I_3$ are
\[
\I_{63}=\{63,95,111,119,123,125,126\}\quad\text{and}\quad
\I_{31}=\{31,62,79,103,115,121,124\},
\]
which are contained in
$\Delta_2${.} {Hence,} $-\Delta_0\subseteq\Delta_2$, and the inclusions
\eqref{eq:hyp} hold by Lemma~\ref{lem:choice}(ii). The set $\Delta_0$
contains $1,2,3,4$, and $\Delta_0\cup\Delta_1$ contains $0,1,\dots,6$, so that
Lemma~\ref{lem:choice}(v) gives $d\geq5$ and $d_2\geq8$.

The opposite of $\I_5$ is
$\I_{47}=\{47,61,87,94,107,117,122\}\subseteq\Delta_2$. Thus,
$\Delta_1\cap(-\Delta_1)=\I_0$ and $\rho_0=1$, and we have to split a coset
(Section~\ref{sec:choice}){.} {Without} splitting, the code
$[[127,91]]_2$ cannot be obtained in this way. We split $\I_{47}$ with
$\ell=1$. Let
$\vv{w}=\ev(\Ttr({Z}^{47}))$, which is the first vector of the standard basis of
$\Es{47}$, and let $L'$ be spanned by the vectors $\ev(\Ttr(\xi^{l}{Z}^{47}))$,
$1\leq l\leq6$. Then,
\[
C_1=E_{\I_0\cup\I_5}\oplus\langle\vv{w}\rangle\qquad\text{and}\qquad
C_2=L'\oplus E_{\Delta_2\setminus\I_{47}}.
\]

By Lemma~\ref{lem:choice}(i) and (iii), $k=113$, $k_1=9$,
$k_2=104$, $\rho=3$ and $s=6$. By Theorem~\ref{teo:cyclicconstruction}, we
obtain stabilizer codes with parameters
\[
\Bigl[\Bigl[\,127,\;127-2\cdot14-8-1,\;\geq\min\Bigl\{8,\Bigl\lceil\tfrac{3}{2}\cdot5\Bigr\rceil\Bigr\}\Bigr]\Bigr]_2
=[[127,90,\geq8]]_2 .
\]

Now, let us give the matrices $G_1$, $J_F$ and $A_1$. Let
$\vv{g}_l=\ev(\Ttr(\xi^{l}{Z}^{5}))$, $0\leq l\leq6$, which form the standard
basis of $\Es{5}$, and take as $G_1$ the matrix with rows
$\mathbf{1},\vv{g}_0,\vv{w},\vv{g}_1,\dots,\vv{g}_6$. A direct computation
shows that $\vv{g}_1,\dots,\vv{g}_6$ are orthogonal to $\vv{w}$, that
$\inner{\vv{g}_0}{\vv{w}}=1$, and that
\[
J_F=J_1=\begin{pmatrix}J_0&0\\ 0&0_6\end{pmatrix},\qquad
J_0=\diag(1,{\Pi_2})=\begin{pmatrix}1&0&0\\ 0&0&1\\ 0&1&0\end{pmatrix}.
\]
By Theorem~\ref{teo:existence}, the suitable matrices are $A_1=X^{t}$, where
$X$ is a solution of $\mathcal{P}(J_F)$. Let $\theta$ be a root of
$x^{3}+x+1$. The Gram matrix $B_1=(\Tr(\theta^{i+j}))_{0\leq i,j\leq2}$ of
the trace form of $\mathbb{F}_8$ over $\mathbb{F}_2$ is exactly $J_0$, because
$\Tr(1)=\Tr(\theta^{3})=1$ and $\Tr(\theta)=\Tr(\theta^{2})=\Tr(\theta^{4})=0$.
Hence, by the proof of Theorem~\ref{teo:trace}, the companion matrix
\[
M_3=\begin{pmatrix}0&1&0\\ 0&0&1\\ 1&1&0\end{pmatrix}
\]
of $x^{3}+x+1$ is a solution of $\mathcal{P}(J_0)$. By
Theorem~\ref{teo:singular}, $X=\diag(M_3,M_6)$ is a solution of
$\mathcal{P}(J_F)$, where $M_6$ is the companion matrix of the irreducible
polynomial $x^{6}+x+1$, with ones on the superdiagonal and last row
$(1,1,0,0,0,0)$. We take $A_1=X^{t}=\diag(M_3^{t},M_6^{t})$, whose
characteristic polynomial $(x^{3}+x+1)(x^{6}+x+1)$ has no roots in
$\mathbb{F}_2$. {By Theorem~\ref{teo:existence}, the code
$\St(G_1,A_1;G_2)$ is dual-containing and has dimension
$k_1+2k_2=k+k_2=217$.}

To conclude, we provide the minimum distance of the stabilizer code. The vector $\vv{y}\in\mathbb{F}_2^{127}$ whose
support is $\{17,18,31,52,63,69,97,104\}$ lies in $C_2$ and satisfies
$\vv{y}G_1^{t}\neq\vv{0}$ and $\wt(\vv{y})=8$. By
Proposition~\ref{pro:exactdistance}, with $\delta_0=8$, the stabilizer code
is a pure $[[127,90,8]]_2$ code.

Splitting $\I_{47}$ with $\ell=2$ instead, we obtain in the same way
$\rho=5$, $s=5$ and a pure $[[127,89,8]]_2$ code (see
\nb{the next} Section~\ref{sec:newcodes}).

\subsection{New binary quantum codes}\label{sec:newcodes}

We now present some codes that can be obtained with
Theorem~\ref{teo:cyclicconstruction}. For $n=127$, we use the field of
Section~\ref{sec:example}, and, for $n=255$, we take
$\mathbb{F}_{256}=\mathbb{F}_2[t]/(t^8+t^4+t^3+t^2+1)$, with $\xi$ the class
of $t$. Table~\ref{tab:codes} gives, for each code, the sets $\Delta_0$ and
$\Delta_1$, through the minimal representatives of their cosets{.} {The} set
$\Delta_2$ is the union of the remaining cosets. \nb{Table~\ref{tab:codes}} also gives the split
coset $\I_{-a}$ and the number $\ell${.} {In} all cases, $\I_a\subseteq\Delta_1$.
The values of $k_1$, $k_2$, $\rho$ and $s$ follow from
Lemma~\ref{lem:choice}(i) and (iii), and the bounds on $d$ and $d_2$ from
Lemma~\ref{lem:choice}(v). In all cases, $-\Delta_0\subseteq\Delta_2$,
$\I_0\subseteq\Delta_1$, $\rho\neq1$ and $s\neq1$, so that
Theorem~\ref{teo:cyclicconstruction} applies.

\begin{table}[ht]
\centering
\caption{Data of the codes of Section~\ref{sec:newcodes}}\label{tab:codes}
\setlength{\tabcolsep}{4pt}
\begin{tabular}{@{}lccccccccc@{}}
\toprule
Code & $\Delta_0$ & $\Delta_1$ & Split coset & $\ell$ & $k_1$ & $k_2$ & $\rho$ & $s$ & $d\geq$, $d_2\geq$\\
\midrule
$[[127,41,16]]_2$ & $1,3,5,7,9$ & $0,11,13$ & $\I_{29}$ & $1$ & $16$ & $76$ & $3$ & $13$ & $11$, $16$\\
$[[127,40,16]]_2$ & $1,3,5,7,9$ & $0,11,13$ & $\I_{29}$ & $2$ & $17$ & $75$ & $5$ & $12$ & $11$, $16$\\
$[[127,90,8]]_2$ & $1,3$ & $0,5$ & $\I_{47}$ & $1$ & $9$ & $104$ & $3$ & $6$ & $5$, $8$\\
$[[127,89,8]]_2$ & $1,3$ & $0,5$ & $\I_{47}$ & $2$ & $10$ & $103$ & $5$ & $5$ & $5$, $8$\\
$[[255,212,8]]_2$ & $1,3$ & $0,5,85$ & -- & $0$ & $11$ & $228$ & $3$ & $8$ & $5$, $8$\\
$[[255,213,8]]_2$ & $1,3$ & $0,5$ & $\I_{95}$ & $1$ & $10$ & $229$ & $3$ & $7$ & $5$, $8$\\
\bottomrule
\end{tabular}
\end{table}

For every code, the rows of $G_1$ are the standard bases of the codes
$\Es{b}$ with $\I_b\subseteq\Delta_1$, in increasing order of $b$, followed
by the basis of $L$, except for $[[127,90,8]]_2$, for which we use the matrix
$G_1$ of Section~\ref{sec:example}. The rows of $G_2$ are the vectors of the
basis of $L'$, if any, followed by the standard bases of the codes $\Es{b}$
with $\I_b\subseteq\Delta_2$, $\I_b\neq\I_{-a}${.} {Their} order does not affect
the code $\St(G_1,A_1;G_2)$. The matrix $A_1$ is constructed as in
Section~\ref{sec:A1distance}.

The minimum distances are exact. For each code, a randomized search based on
information sets found a word $\vv{y}\in C_2$ with
$\vv{y}G_1^{t}\neq\vv{0}$ and $\wt(\vv{y})=\delta_0$, where $\delta_0=16$ for
the codes of length $127$ with $d_2\geq16$ and $\delta_0=8$ for the other
ones. Table~\ref{tab:appwords} gives their supports, the coordinates being
indexed by $1,\dots,n$. By Proposition~\ref{pro:exactdistance}, every matrix
$A_1$ given by Theorem~\ref{teo:cyclicconstruction} yields pure codes with
the parameters of Table~\ref{tab:codes}.

\begin{table}[ht]
\centering
\caption{Supports of the words $\vv{y}$ used in
Proposition~\ref{pro:exactdistance}}\label{tab:appwords}
\small
\setlength{\tabcolsep}{4pt}
\begin{tabular}{@{}lcp{9.5cm}@{}}
\toprule
Code & $\wt(\vv{y})$ & Support of $\vv{y}$\\
\midrule
$[[127,41,16]]_2$ & $16$ & \raggedright $3,\allowbreak 16,\allowbreak 20,\allowbreak 34,\allowbreak 36,\allowbreak 45,\allowbreak 53,\allowbreak 54,\allowbreak 62,\allowbreak 70,\allowbreak 79,\allowbreak 86,\allowbreak 90,\allowbreak 105,\allowbreak 115,\allowbreak 117$\tabularnewline
$[[127,40,16]]_2$ & $16$ & \raggedright $11,\allowbreak 17,\allowbreak 22,\allowbreak 25,\allowbreak 39,\allowbreak 40,\allowbreak 48,\allowbreak 65,\allowbreak 73,\allowbreak 77,\allowbreak 95,\allowbreak 102,\allowbreak 104,\allowbreak 110,\allowbreak 113,\allowbreak 122$\tabularnewline
$[[127,90,8]]_2$ & $8$ & \raggedright $17,\allowbreak 18,\allowbreak 31,\allowbreak 52,\allowbreak 63,\allowbreak 69,\allowbreak 97,\allowbreak 104$\tabularnewline
$[[127,89,8]]_2$ & $8$ & \raggedright $4,\allowbreak 5,\allowbreak 37,\allowbreak 66,\allowbreak 71,\allowbreak 92,\allowbreak 107,\allowbreak 117$\tabularnewline
$[[255,212,8]]_2$ & $8$ & \raggedright $10,\allowbreak 48,\allowbreak 75,\allowbreak 105,\allowbreak 109,\allowbreak 205,\allowbreak 220,\allowbreak 231$\tabularnewline
$[[255,213,8]]_2$ & $8$ & \raggedright $10,\allowbreak 58,\allowbreak 93,\allowbreak 95,\allowbreak 117,\allowbreak 118,\allowbreak 136,\allowbreak 155$\tabularnewline
\bottomrule
\end{tabular}
\end{table}

\subsection{Comparison with other constructions}\label{sec:comparison}

Steane's enlargement and its generalizations to arbitrary finite fields
(Remark~\ref{rem:steane}) require $C_2^{\perp}\subseteq C_2$, and then
$J_F=0$. Our construction keeps the code
$\St(G_1,A_1;G_2)$ and Steane's bound, but it only requires
$C^{\perp}\subseteq C_2$, at the price of the condition $A_1^{t}J_F=J_FA_1$.
In none of our codes does $C_2$ contain its dual, and hence our
constructions are not instances of Steane's enlargement. They are not
instances of the Steane-like enlargement of \cite[Theorem~3]{QINP} either,
whose codes contain a
dual-containing code $C'\times C''$. Indeed, {assume that $C'\times
C''\subseteq\St(G_1,A_1;G_2)$.} {If $(\vv{0}\mid\vv{w})$ lies in
$\St(G_1,A_1;G_2)$, then $\vv{w}\in C_2$, because $C_1\cap C_2=\{\vv{0}\}$;
if $(\vv{u}\mid\vv{0})$ does, then $\vv{u}\in C_2$, because, in addition,
$A_1$ is nonsingular (it has no eigenvalue $0$). Hence, $C',C''\subseteq C_2$,}
and then $C'^{\perp}\subseteq C''$ would give
$C_2^{\perp}\subseteq C''^{\perp}\subseteq C'\subseteq C_2${, which is
false because $C_2$ does not contain its dual}.

The fact that $C_2$ need not contain its dual is what allows our
construction to improve on Steane's enlargement of cyclic codes, which are a
standard source of stabilizer codes \cite{Aly}. Assume that
$C_2=E_{\Delta_2}$ contains its dual. By Proposition~\ref{pro:jfacts}(iii),
$C_2^{\perp}=\bigoplus_{\I_b\not\subseteq\Delta_2}\Es{-b}$, and hence
$\I_{-b}\subseteq\Delta_2$ for every coset $\I_b\not\subseteq\Delta_2$. Since
$\I_0$ is self-opposite, this forces $\I_0\subseteq\Delta_2$. Therefore, the
cyclically consecutive integers outside $\Delta_2$ that bound $d_2$ by
Proposition~\ref{pro:jfacts}(iv) cannot include $0$. In our construction,
$\I_0\subseteq\Delta_1$, and these integers may include $0$. For instance,
the bound $d_2\geq8$ requires seven cyclically consecutive integers outside
$\Delta_2$. For our codes with $d_2\geq8$, we use $0,1,\dots,6$, which lie in
$\I_0\cup\I_1\cup\I_3\cup\I_5$, a set with $3m+1$ elements, whereas the
integers $1,\dots,7$, for instance, lie in $\I_1\cup\I_3\cup\I_5\cup\I_7$,
which has $4m$ elements when $m\in\{7,8\}$. Thus, the complement of
$\Delta_2$ can have $m-1$ fewer elements, and $C_2$ can be larger.

Since our codes are pure, the propagation rules of
\cite[Theorem~6]{Calderbank} give further codes. Namely, they give
$[[254,214,\geq7]]_2$ from $[[255,213,8]]_2$ and $[[254,213,\geq7]]_2$ from
$[[255,212,8]]_2$, and they also give codes with parameters
{$[[127,40,\geq16]]_2$, $[[127,89,\geq8]]_2$ and $[[255,212,\geq8]]_2$, which
are those of three codes of Table~\ref{tab:codes},} from
$[[127,41,16]]_2$, $[[127,90,8]]_2$ and $[[255,213,8]]_2$, respectively.

Table~\ref{tab:comparison} compares all these codes with Steane's
enlargement of narrow-sense BCH codes \cite{Aly} with $d\geq5$ and
$d_2\geq8$, which we computed for $n=127$ and $255$, and with the lower
bounds of the online tables of Grassl \cite{codetables-qecc} for the same
length and dimension. The minimum distance of each of our codes exceeds the
latter bound by one.

\begin{table}[ht]
\centering
\caption{Comparison of our codes with Steane's enlargement of BCH codes and
with \cite{codetables-qecc}}\label{tab:comparison}
\begin{tabular}{@{}lcc@{}}
\toprule
Our code & Steane's enlargement of BCH codes & Lower bound in \cite{codetables-qecc}\\
\midrule
$[[127,41,16]]_2$ & -- & $15$\\
$[[127,40,16]]_2$ & -- & $15$\\
$[[127,90,8]]_2$ & $[[127,85,\geq8]]_2$ & $7$\\
$[[127,89,8]]_2$ & $[[127,85,\geq8]]_2$ & $7$\\
$[[255,213,8]]_2$ & $[[255,207,\geq8]]_2$ & $7$\\
$[[255,212,8]]_2$ & $[[255,207,\geq8]]_2$ & $7$\\
$[[254,214,\geq7]]_2$ & -- & $6$\\
$[[254,213,\geq7]]_2$ & -- & $6$\\
\bottomrule
\end{tabular}
\end{table}

\FloatBarrier
{\section*{Statements and Declarations}

\subsection*{Author Contributions}
All authors contributed equally to this work.

\subsection*{AI Use Declaration}
The authors conceived the objectives of this work and most of the proofs in
the manuscript. Claude Opus~5.5 (Anthropic) was used to help refine some of
the proofs and to improve the English writing of the manuscript.
}


\end{document}